\documentclass[runningheads]{llncs}
\pdfoutput=1
\usepackage[T1]{fontenc}
\usepackage{newtxtext}
\usepackage[varvw]{newtxmath}
\usepackage{graphicx}
\usepackage{listings}
\usepackage{tikz}
\usetikzlibrary{arrows.meta,positioning}
\usepackage{colortbl}
\definecolor{champbg}{HTML}{E6F2FF}
\definecolor{hdrbg}{HTML}{F3F7FC}
\definecolor{sumrowbg}{HTML}{F8FAFD}
\definecolor{tblrule}{HTML}{B8C7D9}
\definecolor{figNodeFill}{HTML}{F8FAFC}
\definecolor{figNodeDraw}{HTML}{94A3B8}
\definecolor{figGoalFill}{HTML}{ECF8E6}
\definecolor{figGoalDraw}{HTML}{6CBF68}
\definecolor{figRankFill}{HTML}{EAF3FF}
\definecolor{figRankDraw}{HTML}{5596EC}
\definecolor{figEdge}{HTML}{475569}
\definecolor{figCancel}{HTML}{94A3B8}
\arrayrulecolor{tblrule}
\newcommand{\champ}[1]{\cellcolor{champbg}\textbf{#1}}

\newcommand{\papertitle}{Vigil: Scalable Deductive Liveness Verification for RTL}

\usepackage[hidelinks,pdfusetitle=false]{hyperref}
\hypersetup{
  pdfauthor={Jingyu Ke, Boxuan Liang, Jingyang Li, Guoqiang Li},
  pdftitle={\papertitle},
  pdfsubject={},
  pdfkeywords={Hardware verification, Liveness, Deductive verification}
}

\newcommand{\tool}{\textsc{Vigil}}

\newcommand{\Runs}{\operatorname{Runs}}

\newcommand{\SCCp}{\operatorname{SCC}^+}
\newcommand{\rulename}[1]{\textsc{#1}}

\begin{document}

\title{\papertitle}
\titlerunning{\papertitle}

\author{Jingyu Ke \and
Boxuan Liang \and
Jingyang Li \and
Guoqiang Li}
\authorrunning{J. Ke et al.}
\institute{Shanghai Jiao Tong University, Shanghai, China\\
\email{\{windocotber,liang.bx,lijjjjj,li.g\}@sjtu.edu.cn}}
\maketitle

\begin{abstract}
Verifying unbounded liveness of register-transfer-level (RTL) hardware is
essential for ruling out deadlocks, livelocks, and starvation that can hang a
system even when all safety invariants hold, yet remains intractable on
realistic multi-module designs. Symbolic liveness checkers either blow up in BDD size on wide datapaths or
stall during IC3/PDR reachability search once cross-module handshakes couple
with wide counters. Deductive verification diagrams avoid multi-frame
unrolling via predicate graphs and ranking functions, but embed temporal
acceptance directly into the graph structure and rely on manual node
splitting and rank construction. We present \tool, a deductive RTL liveness
verifier built on a sound certificate calculus for full Linear Temporal Logic
(LTL). \tool\ encodes past temporal obligations in deterministic Boolean
history variables to rewrite specifications and fairness assumptions into
memoryless reactivity normal form, turning arbitrary LTL verification into fair
bad-cycle elimination on a property-free predicate graph. To discharge
candidate strongly connected components (SCCs) without splitting graph nodes,
\emph{activated} bit-vector ranking functions trigger descent on hardware
progress events and reduce proof checking to independent single-step word-level
SMT queries, complemented by symbolic lasso and recurrent-set refutation
witnesses. An LLM-driven counterexample-guided loop automates search by
generating and refining candidate certificates from obligation-local checker
diagnostics. Across
$340$ SystemVerilog liveness benchmarks, including designs from
OpenTitan, CVA6, and PULP, \tool\ resolves $338$ ($99.4\%$), proving $322$ and
refuting $16$, versus $241$ ($70.9\%$) for nuXmv, and $99$ of
$101$ ($98.0\%$) multi-module designs, including all $28$ ($100\%$) supported
by baseline frontends versus $8$ ($28.6\%$) for SymbiYosys and $7$ ($25.0\%$)
for nuXmv.

\end{abstract}

\section{Introduction}
\label{sec:introduction}

A register-transfer-level (RTL) hardware design can satisfy every safety
invariant and still hang in silicon when cache controllers or interconnects
enter an emergent deadlock, livelock, or starvation
cycle~\cite{gotmanov2011deadlock,orenes2021autosva}, risking post-silicon errata
or costly respins. Ruling out such hangs requires verifying unbounded
\emph{liveness}: finite simulation cannot exclude eventual stalls, and
fixed-window bounded-response approximations~\cite{seligman2023formal} either
spuriously fail under unbounded fair backpressure or become intractable across
exponential counter delays. Yet while SAT- and IC3-based engines have made
large-scale RTL safety verification routine, unbounded liveness verification
continues to lag far behind on realistic multi-module
hardware~\cite{mcmillan2024scale,froleyks2026liveness}.

Indeed, while symbolic liveness checkers handle isolated control logic, open
frontends exclude most four-state and multi-clock SystemVerilog designs from
OpenTitan, CVA6, and PULP, and even on the $28$ supported multi-module designs
the strongest baseline resolves only $8$ ($28.6\%$;
Sect.~\ref{sec:eval-performance}). Over the specification--hardware product,
BDD fixpoints blow up with datapath width, while
IC3/PDR~\cite{bradley2011ic3} engines cast fair-cycle absence as reachability,
duplicating the state vector in liveness-to-safety~\cite{biere2002l2s} or
blocking recurrences in $k$-liveness~\cite{claessen2012kliveness} and shoal
blocking~\cite{xia2024rlive}. Synthesizing invariants across frames from
bit-level clauses or step interpolants fails to generalize once cross-module
handshakes couple with wide counters, blowing up recurrence bounds and frame
clauses.

Deductive verification diagrams~\cite{manna1994diagrams,browne1995gvd} and
deductive model checking (DMC)~\cite{sipma1999dmc} avoid multi-step frame
unrolling by abstracting the state space into a finite graph of first-order
predicates, supplemented by well-founded ranks or dual falsification diagrams.
Yet these frameworks track $\omega$-automaton or temporal-tableau acceptance in
the graph topology itself, splitting nodes along temporal property states and
enlarging the strongly connected components (SCCs), while relying on
interactive guidance to supply splitting predicates, invariants, and ranks.

In this paper, we adopt a different deductive design: we keep the abstract
predicate graph dedicated to the RTL design's intrinsic state-transition
semantics, free of temporal property tracking, so that full-LTL verification
reduces uniformly to ruling out fair bad cycles over compact SCCs. We formulate
a certificate calculus for full LTL~\cite{baier2008principles} around two
complementary techniques that realize this principle. First, building on
deterministic \emph{history variables}~\cite{abadi1991existence} and the
Manna--Pnueli reactivity
hierarchy~\cite{lichtenstein1985glory,manna1990hierarchy}, formula-level
reactivity reduction records past temporal dependencies in compact Boolean
state bits and rewrites the specification and fairness assumptions into
memoryless reactivity normal form, reducing arbitrary LTL contracts to
bad-cycle absence on the graph. Second, because reduced recurrence literals can
still hold on hardware stutter steps where no datapath progress occurs,
\emph{activated} bit-vector ranking functions decouple rank descent from
formula recurrence predicates: each rank specifies its own hardware progress
trigger to prune active transitions and recursively slice residual subgraphs in
place via single-step word-level SMT obligations, avoiding history-induced node
splitting while dual lasso and recurrent-set rules certify violations.

We realize this calculus in
\tool\footnote{\url{https://github.com/WindOctober/Vigil}}, pairing an
independent SystemVerilog certificate checker with an LLM-driven
counterexample-guided refinement loop.
The LLM generates candidate source-level proof or refutation certificates over
the RTL design, and whenever an obligation fails, the checker returns a
localized counterexample at the violating formula, transition, or stalling
sub-SCC. These obligation-local diagnostics guide targeted repairs without
disturbing verified components and allow search to pivot self-correctingly
between proof and refutation when property truth is unknown a priori.

In summary, this paper makes three contributions:
\begin{itemize}
  \item \textbf{Reactivity-reduced full-LTL certificate calculus}
    (Sects.~\ref{sec:logical-layer} and~\ref{sec:refutation}): A sound and
    existentially complete calculus for finite-state RTL models that reduces
    arbitrary LTL contracts under fairness to memoryless bad-cycle absence via
    deterministic history variables, paired with dual lasso and recurrent-set
    refutations.
  \item \textbf{Activated bit-vector ranking over coarse predicate graphs}
    (Sects.~\ref{sec:design-layer}--\ref{sec:ranking}): Activated bit-vector
    ranking functions and factored Streett pruning over coarse predicate graphs
    that decouple rank descent from recurrence predicates and discharge SCCs in
    place via single-step word-level SMT checks without inflating SCCs.
  \item \textbf{Automated SystemVerilog verification and evaluation}
    (Sects.~\ref{sec:implementation}--\ref{sec:evaluation}): The \tool\
    framework, pairing a four-state, multi-clock SystemVerilog checker with an
    LLM-driven refinement loop to resolve $338$ of $340$ ($99.4\%$) benchmarks
    from OpenTitan, CVA6, PULP, and prior suites ($241$, $70.9\%$ for nuXmv)
    and $99$ of $101$ ($98.0\%$) multi-module designs, including all $28$
    ($100\%$) on the baseline-supported subset versus at most $8$ ($28.6\%$).
\end{itemize}

\section{Preliminaries}
\label{sec:background}

\paragraph{RTL models.}
We represent an RTL design as a symbolic transition system $M=(X,U,I,T)$ over
finite-width state and input variables $X$ and $U$ with state space
$\mathcal S$, input space $\mathcal U$, initial-state predicate $I(X)$, and
transition relation $T(X,U,X')$~\cite{mann2021pono,goel2019rtl}. An execution
of $M$ is an infinite sequence $\rho=s_0\,u_0\,s_1\,u_1\cdots$ with
$s_t\in\mathcal S$, $u_t\in\mathcal U$, $I(s_0)$, and $T(s_t,u_t,s_{t+1})$
for all $t\geq0$; we write $\Runs(M)$ for the set of executions of $M$.
Specifications observe executions through a finite set $AP$ of atomic
propositions $p:\mathcal S\times\mathcal U\to\mathbb B$, whose Boolean
combinations are \emph{position predicates}. A subset $\sigma\subseteq AP$ is
a \emph{letter}, an infinite sequence
$w=\sigma_0\sigma_1\cdots\in(2^{AP})^\omega$ is a \emph{word}, and each
$\rho\in\Runs(M)$ induces the word $w_\rho=\sigma_0\sigma_1\cdots$ with
$\sigma_t=\{p\in AP\mid p(s_t,u_t)\}$.

\paragraph{Linear temporal logic with past.}
Formulas of linear temporal logic with past~\cite{lichtenstein1985glory}
follow
$\varphi ::= p \mid \neg\varphi \mid \varphi\land\varphi
\mid \mathbf X\varphi \mid \varphi\,\mathbf U\,\varphi
\mid \mathbf Y\varphi \mid \varphi\,\mathbf S\,\varphi$ with $p\in AP$.
For a word $w=\sigma_0\sigma_1\cdots$ and position $t\geq0$, Boolean
connectives are standard, $w,t\models p$ iff $p\in\sigma_t$, and
\begin{align*}
  w,t\models\mathbf X\varphi &\iff w,t+1\models\varphi,
  \qquad
  w,t\models\mathbf Y\varphi \iff t>0\land w,t-1\models\varphi,\\
  w,t\models\varphi\,\mathbf U\,\psi &\iff
    \exists k\geq t.\ w,k\models\psi\land
    \forall j\in[t,k).\ w,j\models\varphi,\\
  w,t\models\varphi\,\mathbf S\,\psi &\iff
    \exists k\leq t.\ w,k\models\psi\land
    \forall j\in(k,t].\ w,j\models\varphi.
\end{align*}
Derived operators are $\mathbf F\varphi=\top\,\mathbf U\,\varphi$ and
$\mathbf G\varphi=\neg\mathbf F\neg\varphi$. An \emph{LTL formula} contains
neither $\mathbf Y$ nor $\mathbf S$, whereas a \emph{past formula} contains
neither $\mathbf X$ nor $\mathbf U$, so its truth at $t$ depends only on
$\sigma_0\cdots\sigma_t$. We write $w\models\varphi$ for $w,0\models\varphi$,
$\models\varphi$ when $w\models\varphi$ for all $w\in(2^{AP})^\omega$, and
$\rho\models\varphi$ iff $w_\rho\models\varphi$. Given an LTL specification
$\Phi$ and LTL assumptions $\mathcal F$, verification asks whether
$M\models_{\mathcal F}\Phi$, meaning that every $\rho\in\Runs(M)$ with
$\rho\models\mathcal F$ satisfies $\rho\models\Phi$.

\paragraph{Reactivity normal form.}
In the Manna--Pnueli temporal hierarchy~\cite{manna1990hierarchy},
recurrences $\mathbf{GF}\,p$ and persistences $\mathbf{FG}\,q$ over position
predicates depend only on which predicates hold infinitely often. Admitting
past formulas as arguments yields a normal form characterizing the general
reactivity class~\cite{lichtenstein1985glory,manna1990hierarchy,esparza2024normalization}.

\begin{theorem}[Reactivity normal form~\cite{lichtenstein1985glory,manna1990hierarchy}]
\label{thm:reactivity}
For every LTL formula $\varphi$, there exist past formulas
$p_1,q_1,\ldots,p_n,q_n$ such that
$\models\varphi\leftrightarrow\bigwedge_{i=1}^{n}
  (\mathbf{GF}\,p_i\lor\mathbf{FG}\,q_i)$.
\end{theorem}

\section{Motivating Example}
\label{sec:overview}

\begin{figure}[!t]
\centering
\begin{minipage}[t]{0.42\textwidth}
\vspace{0pt}
\begin{lstlisting}[language=Verilog,basicstyle=\ttfamily\scriptsize,
  morekeywords={assume,assert,property,disable,iff,s_eventually,clocking,endclocking},
  columns=fullflexible,keepspaces=true,showstringspaces=false,
  xleftmargin=0mm,xrightmargin=0mm,aboveskip=0pt,belowskip=0pt]
reg [1:0] h, t;  reg [3:0] v;
wire push = in_val && !(&v);
wire pop  = (|v) && out_rdy;
wire [3:0] add = (4'b1<<h) & {4{push}};
wire [3:0] clr = (4'b1<<t) & {4{pop}};
always @(posedge clk)
  if (!rst_n) {h, t, v} <= 8'd0;
  else begin
    if (push) h <= h + 2'd1;
    if (pop)  t <= t + 2'd1;
    v <= add | (v & ~clr);
  end

wire [1:0] s;  reg [3:0] m;
wire set    = push && (h == s);
wire retire = pop  && (t == s);
always @(posedge clk)
  if (!rst_n) m <= 0;
  else m <= m + set - retire;
default clocking cb @(posedge clk);
endclocking
assume property ($stable(s));
assume property (disable iff (!rst_n)
  (|v) |-> s_eventually out_rdy);
assert property (disable iff (!rst_n)
  (|m) |-> s_eventually(v[s] && t==s));
\end{lstlisting}
\end{minipage}\hfill
\begin{minipage}[t]{0.56\textwidth}
\vspace{0pt}
\centering
\begin{tikzpicture}[
  >=Stealth,semithick,y=1.20cm,draw=figEdge,
  region/.style={draw=figNodeDraw,fill=figNodeFill,rounded corners=3pt,align=center,
    font=\scriptsize,text=black!85,minimum width=18mm,minimum height=9.5mm,inner sep=3pt},
  goalregion/.style={region,draw=figGoalDraw,fill=figGoalFill,line width=0.75pt},
  rankregion/.style={region,draw=figRankDraw,fill=figRankFill,line width=1.05pt},
  cancel/.style={dashed,draw=figCancel},
  every loop/.style={looseness=4.5,min distance=4.5mm}]
  \node[region] (u) at (0,0) {\textbf{Uninit}\\$\mathit{unknown}(h,t,v)$};
  \node[region] (e) at (0,-1.4) {\textbf{Empty}\\$v=0$};
  \node[goalregion] (f) at (0,-3.0) {\textbf{Front}\\$v[s]\land t=s$};
  \node[region] (o) at (-1.62,-4.6) {\textbf{Other}\\$v\neq0\land\neg v[s]$};
  \node[rankregion] (b) at (1.62,-4.6) {\textbf{Behind}\\$v[s]\land t\neq s$};
  \draw[->] (-1.60,0) -- (u);
  \path[->]
    (u) edge[loop right] (u)
    (u) edge (e)
    (e) edge[loop right] (e)
    (o) edge[loop left] (o)
    (f) edge[loop right] (f)
    (b) edge[loop right] (b);
  \draw[<->] (e) to[bend right=20] (o);
  \draw[<->] (e) -- (f);
  \draw[<->] (o) -- (f);
  \draw[->] (o) to[bend left=13] (b);
  \draw[->] (b) to[bend left=12] (f);
  \draw[->,cancel] (b) to[bend right=22] (e);
  \node[font=\scriptsize,align=center,fill=figRankFill!65,draw=figRankDraw!45,
    rounded corners=2.5pt,inner xsep=4pt,inner ysep=2pt,text=black!85] at (0,-5.58)
    {Rank on \textbf{Behind}: $r=(s-t)\bmod4$\\[1pt]
     $\neg\mathit{pop}\Rightarrow r'=r,\quad \mathit{pop}\Rightarrow r'=r-1$};
\end{tikzpicture}
\end{minipage}
\caption{Four-slot FIFO source code and SVA specification on the left and
its five-region abstraction on the right, omitting shared inductive
invariants on post-reset nodes. The dashed edge denotes reset cancellation,
green marks the goal \textbf{Front}, and blue marks the ranked region
\textbf{Behind}.}
\label{fig:fifo-example}
\end{figure}
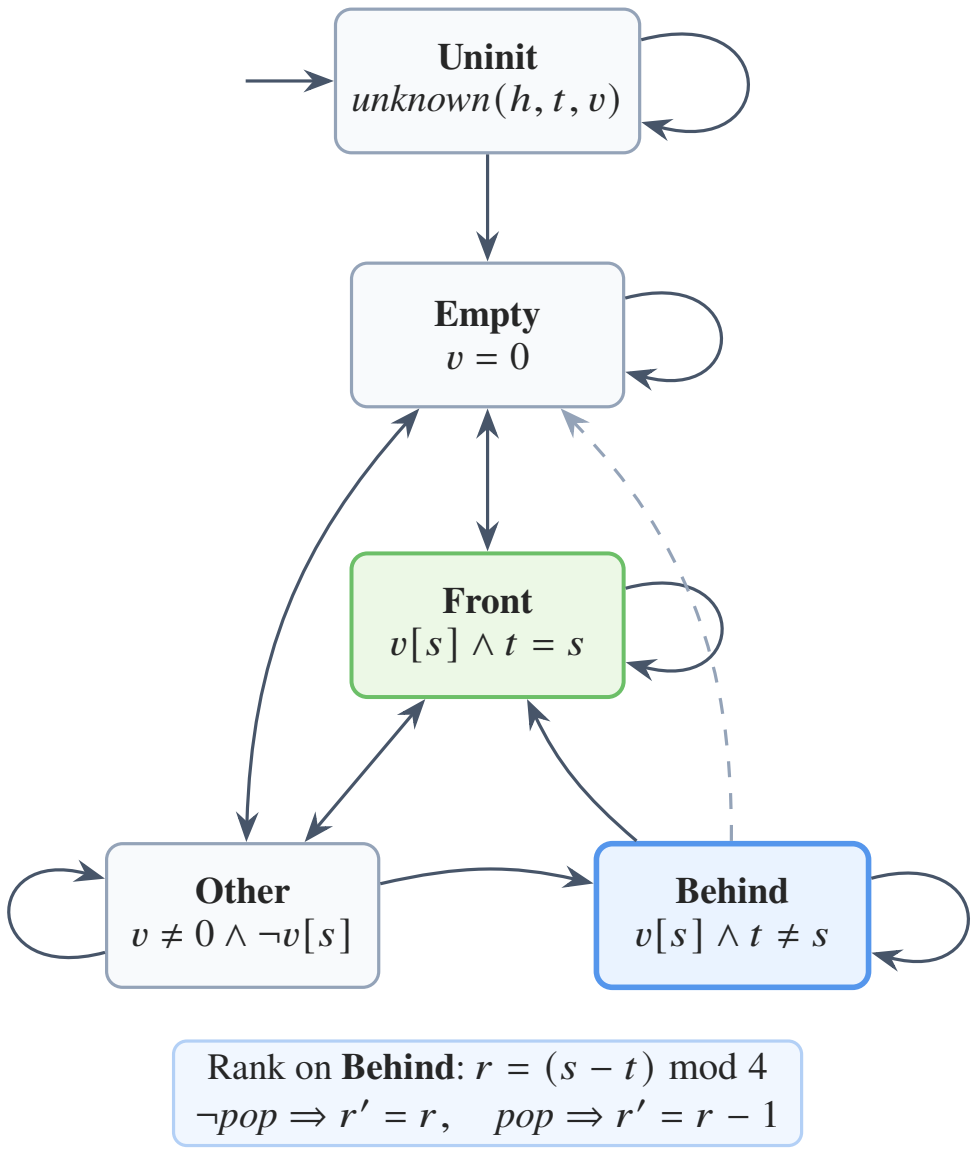

Consider the four-slot circular FIFO from the AutoSVA benchmark
collection~\cite{orenes2021autosva}
on the left of Fig.~\ref{fig:fifo-example}.

Two-bit pointers
$h,t\in\{0,\ldots,3\}$ index the next insertion and removal slots, and the
four-bit occupancy mask $v$ marks buffered slots; initially unknown, $(h,t,v)$
clear to zero on active-low reset \texttt{!rst\_n}, while outside reset
\texttt{push} inserts at~$h$ when \texttt{in\_val} holds on a non-full queue
and \texttt{pop} removes from~$t$ when $v\neq0$ and \texttt{out\_rdy} hold. A
monitor fixes an arbitrary slot $s\in\{0,\ldots,3\}$ via
\texttt{\$stable(s)} and maintains a pending count~$m$ that clears on
\texttt{!rst\_n}, increments on \texttt{push} at $h=s$, and decrements on
\texttt{pop} at $t=s$. With \texttt{!rst\_n} cancelling active obligations,
assertion $\Phi$ requires that whenever $m\neq0$, slot~$s$
eventually reaches queue head $v[s]\land t=s$ under fairness
assumption $\mathcal F_{\mathrm{out}}$ that a nonempty queue eventually
receives \texttt{out\_rdy}:
\begin{equation}
  \begin{aligned}
    \Phi&=\mathbf G\Bigl(m\neq0\rightarrow
      \mathbf F\bigl(\neg\texttt{rst\_n}\lor(v[s]\land t=s)\bigr)\Bigr),\\
    \mathcal F_{\mathrm{out}}&=\mathbf G\Bigl(v\neq0\rightarrow
      \mathbf F\bigl(\neg\texttt{rst\_n}\lor\texttt{out\_rdy}\bigr)\Bigr).
  \end{aligned}
  \label{eq:fifo-target}
\end{equation}

Because $\mathbf F$ is nested inside $\mathbf G$ in~\eqref{eq:fifo-target},
direct state-graph reasoning cannot remember whether an earlier request is
still pending. The certificate therefore introduces two
deterministic Boolean \emph{history variables} in state: $y$ records a
watched request in slot~$s$ that has neither reached the head nor been reset,
and $y_{\mathrm{out}}$ records a nonempty queue still awaiting
\texttt{out\_rdy}, with initial values and clock-step updates
\begin{equation}
  \begin{aligned}
    y_0&=\bot, &\qquad
    y'&=\texttt{rst\_n}\land(m\neq0\lor y)\land\neg(v[s]\land t=s),\\
    y_{\mathrm{out},0}&=\bot, &\qquad
    y_{\mathrm{out}}'&=\texttt{rst\_n}\land(v\neq0\lor y_{\mathrm{out}})
      \land\neg\texttt{out\_rdy}.
  \end{aligned}
  \label{eq:fifo-history}
\end{equation}
Under~\eqref{eq:fifo-history}, the source formulas~\eqref{eq:fifo-target}
rewrite into pure recurrence formulas:
\begin{equation}
  \chi=\mathbf{GF}\bigl(\neg y\lor\neg\texttt{rst\_n}\lor(v[s]\land t=s)\bigr),
  \quad
  \chi_{\mathcal F}=
    \mathbf{GF}\bigl(\neg y_{\mathrm{out}}\lor\neg\texttt{rst\_n}\lor\texttt{out\_rdy}\bigr).
  \label{eq:fifo-reduced}
\end{equation}
Verifying their equivalence to the original LTL
formulas~\eqref{eq:fifo-target} under~\eqref{eq:fifo-history} reduces
verification on the extended system to a memoryless graph proof.

To discharge $\chi_{\mathcal F}\rightarrow\chi$ over the extended RTL
system, the five-region graph on the right of Fig.~\ref{fig:fifo-example}
partitions states by the status of slot~$s$. Local SMT checks of
\emph{initiation} into \textbf{Uninit} and single-step \emph{consecution} along
outgoing edges establish that this graph soundly \emph{over-approximates} all
extended RTL executions while inductively proving the invariants attached to
each node. Because the region predicates in Fig.~\ref{fig:fifo-example}
classify only $(h,t,v)$ relative to~$s$, the certificate conjoins $\neg y$ onto
\textbf{Uninit} and, writing $f$ for $v=\texttt{4'hF}$ and
$d_j=(j-t)\bmod4$ for modular offset from~$t$, attaches a shared state invariant
$\mathcal I$ over known $(h,t,v,m)$ to the four post-reset nodes:
\begin{equation}
  \mathcal I\equiv(f\rightarrow h=t)\land
    \textstyle\bigwedge_{j<4}(v[j]\leftrightarrow f\lor d_j<d_h)\land
    m=v[s]\land(y\rightarrow v[s]).
  \label{eq:fifo-inv}
\end{equation}
Circular \texttt{push} and \texttt{pop} updates maintain $v$ as the contiguous
segment from $t$ to $h$, so an occupied slot~$s$ is never overwritten before
removal, preserving $m=v[s]$ and $y\rightarrow v[s]$.

Since the graph over-approximates all RTL executions, proving
$\chi_{\mathcal F}\rightarrow\chi$ reduces to ruling out counterexample
paths satisfying $\chi_{\mathcal F}$ together with the negated target
$\neg\chi\equiv\mathbf{FG}\bigl(y\land\texttt{rst\_n}\land\neg(v[s]\land t=s)\bigr)$,
which requires an infinite suffix that maintains $y$, avoids reset, and
never reaches $v[s]\land t=s$. Because $\neg y$ on \textbf{Uninit} and
$\mathcal I$ on \textbf{Empty} and \textbf{Other} falsify
$y\land\texttt{rst\_n}$, while $v[s]\land t=s$ holds in \textbf{Front} and $\neg\texttt{rst\_n}$ holds on
the dashed reset edge to \textbf{Empty}, none of those regions or edges can appear in such a
suffix, leaving the \textbf{Behind} self-loop as the sole nontrivial SCC where
a counterexample can remain.

Finally, to rule out infinite residence in \textbf{Behind}, the certificate
attaches the modular queue distance $r=(s-t)\bmod4\in\{1,2,3\}$ shown in
Fig.~\ref{fig:fifo-example}, activated by $\mathit{pop}$. Local SMT checks on
\textbf{Behind} outside reset verify $\neg\mathit{pop}\Rightarrow r'=r$ and
$\mathit{pop}\Rightarrow r'=r-1$, exiting to \textbf{Front} at $r'=0$: bounded
descent allows $\mathit{pop}$ only finitely often, while any $\neg\mathit{pop}$
suffix in \textbf{Behind} satisfies $v\neq0$, forcing $y_{\mathrm{out}}$ to
latch and violate $\chi_{\mathcal F}$ (formalized via activated ranking in
Example~\ref{ex:fifo}).

\section{Temporal Proof Certificates}
\label{sec:method}

Verifying an LTL specification $\Phi$ under assumptions $\mathcal F$ on an
RTL transition system $M$ traditionally entangles hardware state abstraction
with temporal tracking, forcing a product system or verification diagram to
encode both RTL operating modes and the prefix obligations of $\mathbf X$
and $\mathbf U$. By contrast, step invariants $\mathbf G\,a$, recurrences
$\mathbf{GF}\,p$, and persistences $\mathbf{FG}\,q$ over position
predicates constrain single transitions or depend only on which predicates
hold infinitely often, so they can be discharged directly over an abstract
state graph without expanding its topology. Our certificate calculus
exploits this separation to decouple temporal specification verification
from graph-based RTL abstraction in two stages. First, deterministic Boolean
\emph{history variables}~\cite{abadi1991existence} reduce
$(\Phi,\mathcal F)$ to reactivity obligations $(\chi,\chi_{\mathcal F})$
via word-level LTL equivalences checked independently of $M$ in
Sect.~\ref{sec:logical-layer}. Second, over the extended system $\widehat M$, an abstract predicate graph
$\mathcal G$ encodes solely the design's semantic state abstraction, and
temporal verification discharges $\widehat M\models_{\chi_{\mathcal F}}\chi$
on $\mathcal G$ via edge pruning and activated bit-vector ranks without
splitting nodes in Sects.~\ref{sec:design-layer}--\ref{sec:ranking}, or
certifies a violation in Sect.~\ref{sec:refutation}.

\subsection{History Extensions and Reactivity Reduction}
\label{sec:history}
\label{sec:logical-layer}

To keep temporal automaton states out of the abstract graph, we first
encode the past temporal dependencies of $(\Phi,\mathcal F)$ in deterministic
Boolean history variables, as in~\eqref{eq:fifo-history}, making past observations
available in the current state without restricting executions.

\begin{definition}[History extension]
\label{def:history}
A \emph{history extension} over $AP$ consists of a finite set $Y$ of
Boolean variables disjoint from $X\cup U\cup AP$, an initial valuation
$\iota:Y\to\mathbb B$, and a Boolean update expression $\upsilon_y$ over
$AP\cup Y$ for each $y\in Y$. Interpreting each $p\in AP$ as its
predicate $p(X,U)$ on $M=(X,U,I,T)$ defines the extended transition
system $\widehat M=(\widehat X,U,\widehat I,\widehat T)$ over
$\widehat X=X\cup Y$ with state space $\widehat{\mathcal S}$ and
\begin{equation}
  \begin{aligned}
    \widehat I(\widehat X)&=I(X)\land\textstyle\bigwedge_{y\in Y}\bigl(y=\iota(y)\bigr),\\
    \widehat T(\widehat X,U,\widehat X')&=T(X,U,X')\land
      \textstyle\bigwedge_{y\in Y}\bigl(y'=\upsilon_y(X,U,Y)\bigr).
  \end{aligned}
  \label{eq:history-extension}
\end{equation}
\end{definition}

Since each $y'$ is a total function of $(X,U,Y)$ with fixed initialization
$\iota$, $\widehat M$ forms a deterministic history-variable extension of
$M$~\cite{abadi1991existence} whose projection onto $X\cup U$ maps
$\Runs(\widehat M)$ bijectively onto $\Runs(M)$. Because each $\upsilon_y$
is defined over $AP\cup Y$, the same
update rule acts on words independently of $M$: every word
$w=\sigma_0\sigma_1\cdots\in(2^{AP})^\omega$ induces a unique
\emph{extended word}
$\widehat w=\widehat\sigma_0\widehat\sigma_1\cdots\in(2^{AP\cup Y})^\omega$,
whose $t$-th letter $\widehat\sigma_t$ augments $\sigma_t$ with the
variables of $Y$ satisfied at position~$t$, given by
$\widehat\sigma_t\cap AP=\sigma_t$, $y\in\widehat\sigma_0\iff\iota(y)$,
and $y\in\widehat\sigma_{t+1}\iff\widehat\sigma_t\models\upsilon_y$.
Along the unique lift $\widehat\rho\in\Runs(\widehat M)$ of any
$\rho\in\Runs(M)$, the propositions in $AP\cup Y$ satisfied at each
position form $\widehat{w_\rho}$, linking word-level reasoning over
$AP\cup Y$ directly to state-space reasoning on $\widehat M$.

To translate $(\Phi,\mathcal F)$ into obligations that can be checked on an
abstract graph without temporal state splitting while retaining single-step
premises and safety invariants, define a \emph{reactivity formula} over
$AP\cup Y$ in our calculus to have the form
\begin{equation}
  \chi\;=\;\mathbf G\,a\ \land\ \psi,
  \label{eq:reactivity-form}
\end{equation}
where $a$ is a Boolean expression over $AP\cup Y$ and $\psi$ is a memoryless
reactivity combination~\cite{manna1990hierarchy} of atoms $\mathbf{GF}\,p$
and $\mathbf{FG}\,q$ over $AP\cup Y$, with an omitted safety or liveness
conjunct denoting $\top$; formulas already of this form over $AP$ admit
$Y=\varnothing$.

\begin{definition}[Reactivity reduction]
\label{def:logical-certificate}
Given LTL formulas $\Phi$ and $\mathcal F$ over $AP$, a
\emph{reactivity reduction} $(Y,\chi,\chi_{\mathcal F})$ pairs a history
extension $Y$ over $AP$ with reactivity formulas $\chi,\chi_{\mathcal F}$
over $AP\cup Y$ satisfying, for every $w\in(2^{AP})^\omega$,
\textup{(L1)}~$\widehat w\models\chi\iff w\models\Phi$ and
\textup{(L2)}~$\widehat w\models\chi_{\mathcal F}\iff w\models\mathcal F$.
\end{definition}

Combining the trace bijection between $M$ and $\widehat M$ with
\textup{(L1)} and \textup{(L2)} reduces $M\models_{\mathcal F}\Phi$ to
$\widehat M\models_{\chi_{\mathcal F}}\chi$ while preserving
counterexamples in both directions. Moreover, \textup{(L1)} and \textup{(L2)} depend only on the formulas over
$AP$ and the history extension $(Y,\iota,\upsilon)$, reducing
reduction validity to symbolic LTL model checking of
$\chi\leftrightarrow\Phi$ and $\chi_{\mathcal F}\leftrightarrow\mathcal F$
over the finite-state transition system of $(Y,\iota,\upsilon)$ driven by
uninterpreted inputs $AP$.

Theorem~\ref{thm:reactivity} guarantees that such a reduction always
exists: expressing $\Phi$ and $\mathcal F$ as Boolean combinations of
$\mathbf{GF}\,p_i$ and $\mathbf{FG}\,q_i$ over past formulas and unfolding
$\varphi\,\mathbf S\,\psi\equiv\psi\lor\bigl(\varphi\land
\mathbf Y(\varphi\,\mathbf S\,\psi)\bigr)$~\cite{lichtenstein1985glory}
reduces every past argument to current propositions in $AP$ and one-step
delayed subformulas $\mathbf Y\vartheta$. Allocating a history variable
$y_{\mathbf Y\vartheta}\in Y$ initialized to $\bot$ for each such
$\mathbf Y\vartheta$ and updating $y_{\mathbf Y\vartheta}'$ to the Boolean
expression for $\vartheta$, as in~\eqref{eq:fifo-history} of
Sect.~\ref{sec:overview}, eliminates all past operators:

\begin{theorem}[Existence of reactivity reductions]
\label{thm:logical-completeness}
Every pair $(\Phi,\mathcal F)$ of LTL formulas over $AP$ admits a
reactivity reduction $(Y,\chi,\chi_{\mathcal F})$ over pure
$\mathbf{GF}$ and $\mathbf{FG}$ combinations, using at most as many
variables in $Y$ as distinct $\mathbf Y$- and $\mathbf S$-subformulas in
the reactivity normal forms of $\Phi$ and $\mathcal F$.
\end{theorem}

\begin{table}[t]
\caption{Representative reactivity reduction schemas; for every
$w\in(2^{AP})^\omega$, $\widehat w$ satisfies the reactivity formula iff
$w$ satisfies the source formula, with introduced variables initialized
to $\bot$.}
\label{tab:logical-rules}
\centering
\renewcommand{\arraystretch}{1.15}
\begin{tabular}{l@{\quad}l@{\quad}l@{\quad}l}
\hline
\rowcolor{hdrbg}Schema & Source formula & History update & Reactivity formula\\
\hline
\rulename{Next} & $\mathbf G(p\rightarrow\mathbf Xq)$
  & $h'=p$ & $\mathbf G(h\rightarrow q)$\\
\rulename{Resp} & $\mathbf G(p\rightarrow\mathbf Fq)$
  & $y'=(p\lor y)\land\neg q$ & $\mathbf{GF}(\neg y\lor q)$\\
\rulename{Until} & $\mathbf G(p\rightarrow q\,\mathbf U\,r)$
  & $y'=(p\lor y)\land\neg r$
  & $\mathbf G((p\lor y)\land\neg r\rightarrow q)\land
     \mathbf{GF}(\neg y\lor r)$\\
\hline
\end{tabular}
\end{table}

Since automatic normalization to reactivity form can
incur exponential blowup~\cite{esparza2024normalization}, \tool\
treats reactivity reduction as a verifiable certificate interface: a
certificate supplies compact, semantically aligned
history variables and reactivity formulas checked via \textup{(L1)} and
\textup{(L2)}. Table~\ref{tab:logical-rules} lists representative reduction
schemas, with iterated \rulename{Next} encoding $\mathbf X^k$ and proofs
deferred to Appendix~\ref{app:proofs}; conjunctive specifications and
assumptions can likewise be checked per clause over their history support.

\subsection{Abstract Graph Proofs}
\label{sec:design-layer}

Interpreting a validated reactivity reduction $(Y,\chi,\chi_{\mathcal F})$ of
form~\eqref{eq:reactivity-form} on
$\widehat M=(\widehat X,U,\widehat I,\widehat T)$, with
$\chi=\mathbf G\,a\land\psi$ and
$\chi_{\mathcal F}=\mathbf G\,c\land\psi_{\mathcal F}$ over position
predicates on $\widehat M$, leaves the design-level obligation
$\widehat M\models_{\chi_{\mathcal F}}\chi$. Because any execution satisfying
$\chi_{\mathcal F}$ satisfies $c(\widehat X,U)$ along every transition,
restricting $\widehat T$ to
$\widehat T_c(\widehat X,U,\widehat X')=
\widehat T(\widehat X,U,\widehat X')\land c(\widehat X,U)$ defines
$\widehat M_c=(\widehat X,U,\widehat I,\widehat T_c)$, whose executions are
precisely those of $\widehat M$ satisfying $\mathbf G\,c$. Since temporal
tracking has already been absorbed into $(Y,\chi,\chi_{\mathcal F})$, we
over-approximate $\widehat M_c$ by a finite predicate graph whose nodes
abstract only the semantic operating modes of the RTL design, reducing
$\widehat M\models_{\chi_{\mathcal F}}\chi$ to proof obligations over that
fixed graph.

An \emph{abstract graph} over $\widehat M$ is a finite directed
multigraph $\mathcal G=(V,V_0,E,P,g)$ with initial nodes
$V_0\subseteq V$, node state predicates $P_v(\widehat X)$, and edge
guards $g_e(\widehat X,U)$ for $e:v\to v'$ in $E$, representing the
concrete transitions
\begin{equation}
  \widehat T_e(\widehat X,U,\widehat X')=
    P_v(\widehat X)\land g_e(\widehat X,U)\land
    \widehat T_c(\widehat X,U,\widehat X')\land P_{v'}(\widehat X').
  \label{eq:edge-relation}
\end{equation}
The graph \emph{covers} $\widehat M_c$ when initiation and consecution
hold:
\begin{align*}
  \text{(Init)}\quad &\widehat I(\widehat X)\Rightarrow
    \textstyle\bigvee_{v\in V_0}P_v(\widehat X),\\
  \text{(Cons)}\quad &P_v(\widehat X)\land
    \widehat T_c(\widehat X,U,\widehat X')\Rightarrow
    \textstyle\bigvee_{e:v\to v'}
      \bigl(g_e(\widehat X,U)\land P_{v'}(\widehat X')\bigr)
    \quad(\forall v\in V).
\end{align*}
As in classical verification diagrams~\cite{manna1994diagrams,browne1995gvd},
\textup{(Init)} places every initial state in $V_0$ and \textup{(Cons)}
captures every $\widehat T_c$-step from a covered state along an outgoing
edge, so every execution of $\widehat M_c$ embeds as the concrete trace of a
\emph{symbolic graph execution} pairing a path $v_0e_0v_1e_1\cdots$, where
$v_0\in V_0$ and $e_t:v_t\to v_{t+1}$, with an execution
$\widehat s_0\,u_0\,\widehat s_1\,u_1\cdots$ satisfying
$\widehat I(\widehat s_0)$ and
$\widehat T_{e_t}(\widehat s_t,u_t,\widehat s_{t+1})$ for all $t\geq0$.

Checking \textup{(Safe)}~$\widehat T_e(\widehat X,U,\widehat X')\Rightarrow
a(\widehat X,U)$ on every edge $e\in E$ establishes $\mathbf G\,a$ across
all covered executions of $\widehat M_c$. In the remaining liveness
obligation $\psi_{\mathcal F}\rightarrow\psi$, compassion premises in
$\psi_{\mathcal F}$ such as
$\mathbf{GF}\,p\rightarrow\mathbf{GF}\,q\equiv\mathbf{FG}\,\neg p\lor\mathbf{GF}\,q$
correspond to Streett acceptance
pairs~\cite{streett1982propositional,manna1990hierarchy}. Semantically,
placing the Boolean combination $\psi_{\mathcal F}\rightarrow\psi$ of
$\mathbf{GF}$ and $\mathbf{FG}$ atoms in conjunctive normal form
$\bigwedge_{k=1}^{K}\psi_k$, where each clause $\psi_k$ is a disjunction of
$\mathbf{GF}$ and $\mathbf{FG}$ literals, ensures that an execution of
$\widehat M_c$ violates $\psi_{\mathcal F}\rightarrow\psi$ iff some $\psi_k$
is false; pushing negation inward via
$\neg\mathbf{GF}\,p\equiv\mathbf{FG}\,\neg p$ and
$\neg\mathbf{FG}\,q\equiv\mathbf{GF}\,\neg q$ and merging
$\mathbf{FG}\,\eta\land\mathbf{FG}\,\eta'\equiv
\mathbf{FG}(\eta\land\eta')$ rewrites $\neg\psi_k$ as
\begin{equation}
  \neg\psi_k\;\equiv\;\mathbf{FG}\,\eta_k\ \land\
    \bigwedge_{l=1}^{L_k}\mathbf{GF}\,f_{kl}
  \qquad(1\leq k\leq K),
  \label{eq:liveness-terms}
\end{equation}
where an omitted $\mathbf{FG}$ part sets $\eta_k=\top$ and an omitted
$\mathbf{GF}$ part sets $L_k=1$ with $f_{k1}=\top$.

If an execution falsifies $\psi_k$, then~\eqref{eq:liveness-terms} requires
$\eta_k$ to hold at every step after some finite prefix while each $f_{kl}$
recurs infinitely often. For any vertex subset $D\subseteq V$ and step
constraint $\beta(\widehat X,U,\widehat X')$, let
$\mathcal G\upharpoonright_{(D,\beta)}$ denote the subgraph on $D$ with edge
set $E_{D,\beta}$ retaining internal edges $e:v\to v'$ with $v,v'\in D$ for
which $\widehat T_{e,\beta}=\widehat T_e\land\beta$ is satisfiable, and let $\SCCp(H)$ denote the set of nontrivial strongly connected components
(SCCs) of a directed graph $H$, each identified with its vertex subset and
excluding trivial single-node SCCs without self-loops. Because $\mathcal G$ is finite, any execution suffix falsifying
$\psi_k$ eventually traverses only edges of the \emph{restricted graph}
$\mathcal G_k=\mathcal G\upharpoonright_{(V,\eta_k)}$ and remains within a
single $C\in\SCCp(\mathcal G_k)$ reachable from $V_0$ in $\mathcal G$.
Proving $\psi_k$ thus reduces to deriving the refutation judgment
$(C,\eta_k)\vdash_k\bot$ for every reachable $C\in\SCCp(\mathcal G_k)$, where
$(C,\beta)\vdash_k\bot$ asserts that $C$ admits no infinite execution suffix
along which $\beta$ holds at every step and every $f_{kl}$ recurs infinitely
often. Judgment $(C,\beta)\vdash_k\bot$ is defined inductively by finite
derivations; in the simplest case, two per-edge base rules suffice, either
excluding some $f_{kl}$ across $C$ or ranking states into a well-founded
strict order $\prec$ with weak order $x\preceq y\iff(x\prec y\lor x=y)$,
writing $r=r(\widehat X)$ and $r'=r(\widehat X')$:
\begin{equation}
  \frac{\forall e\in E_{C,\beta}.\ \widehat T_{e,\beta}\land f_{kl}\Rightarrow\bot}
       {(C,\beta)\vdash_k\bot}\;\textup{(Evt)}
  \qquad
  \frac{\begin{array}{@{}c@{}}
          \forall e\in E_{C,\beta}.\ \widehat T_{e,\beta}\Rightarrow r'\preceq r\\[1pt]
          \forall e\in E_{C,\beta}.\ \widehat T_{e,\beta}\land f_{kl}\Rightarrow r'\prec r
        \end{array}}
       {(C,\beta)\vdash_k\bot}\;\textup{(Rank)}
  \label{eq:basic-rank}
\end{equation}
for some $l\in\{1,\ldots,L_k\}$.

In practice, however, when $\psi_{\mathcal F}$ conjoins $m$ disjunctive
Streett premises such as $\mathbf{FG}\,\neg p\lor\mathbf{GF}\,q$,
materializing the semantic CNF above eagerly multiplies out all $2^m$ global
choices between $\mathbf{FG}\,\neg p$ and $\mathbf{GF}\,q$ across premises.
Lifting factored Emerson--Lei SCC simplification~\cite{baier2019emptiness} to
symbolic predicate graphs, \tool\ instead keeps those premises unexpanded and
resolves each disjunction $\mathbf{FG}\,\neg p\lor\mathbf{GF}\,q$ lazily on
each candidate SCC $C$: if restricting $C$ to $\neg p$ leaves no nontrivial
SCC, any violating suffix in $C$ must satisfy $\mathbf{GF}\,q$ and $q$ joins
$C$'s required recurrences; symmetrically, if \textup{(Evt)} or
\textup{(Rank)} rules out $\mathbf{GF}\,q$ on $C$, then $\neg p$ must
eventually hold at every step, strengthening $C$'s step constraint and
pruning incompatible edges. If neither branch survives, $C$ is refuted
immediately; case splitting occurs only when both branches remain
viable on $C$, as detailed in Appendix~\ref{app:streett}.

\subsection{Activated Ranking and SCC Refutation}
\label{sec:ranking}

Standard termination proofs require a ranking function $r$ to decrease strictly
at every step; liveness proofs in temporal verification
diagrams~\cite{manna1994diagrams,browne1995gvd} instead require $r$ only to
remain non-increasing across internal transitions and to decrease strictly along
designated helpful or acceptance-pair edges. In~\eqref{eq:basic-rank},
strict descent is triggered by a chosen recurrence literal $f_{kl}$ on a
scoped subgraph region $R\subseteq V$.
Multi-phase termination arguments generalize scalar measures to
lexicographic tuples, such as synthesized lexicographic linear
rankings~\cite{bradley2005linear}; over RTL state, a \emph{bit-vector rank}
on $R\subseteq V$ is a nonempty tuple $r=(b_1,\ldots,b_d)$ of unsigned
fixed-width expressions over $\widehat X$, instantiating $(\preceq,\prec)$ as
standard lexicographic order $(\preceq_{\mathrm{lex}},\prec_{\mathrm{lex}})$
over bounded unsigned integers while $\widehat T$ updates registers under
fixed-width modular arithmetic.

Even with region-local lexicographic tuples, however, instantiating
\textup{(Rank)} in~\eqref{eq:basic-rank} with
$(\preceq_{\mathrm{lex}},\prec_{\mathrm{lex}})$ still requires $r$ to
decrease strictly on every step satisfying a chosen clause literal
$f_{kl}$, whereas after reactivity reduction $f_{kl}$ often holds on steps
where the hardware makes no progress. In particular, reducing a response
assumption $\mathbf G(p\rightarrow\mathbf F q)$ via \rulename{Resp} in
Table~\ref{tab:logical-rules} yields the recurrence literal
$f_{kl}=\neg y\lor q$: on an initial stalled step satisfying
$\neg y\land p\land\neg q$, the response $q$ has not occurred and the
datapath stutters with $r'=r$, yet $f_{kl}$ already holds via $\neg y$.
Direct \textup{(Rank)} on $f_{kl}$ therefore fails unless one either splits
graph nodes by $y$, entangling $\mathcal G$ with the history extension, or
manually couples datapath ranks with history bits.

To decouple rank descent from $f_{kl}$ without complicating the transition
structure of $\mathcal G$, we introduce \emph{activated ranking}: a
bit-vector rank $r_i$ may specify an \emph{activation predicate}
$\alpha_i(\widehat X,U)$ on which $r_i$ strictly decreases while
$\neg\alpha_i$ keeps $r_i$ non-increasing. Because a fixed-width tuple takes only finitely many values,
$\alpha_i$ can then hold only finitely often along any infinite suffix in
$C$, reducing refutation of $C$ to showing under $\neg\alpha_i$
that the fairness literals cannot all recur without triggering $\alpha_i$.
By the same finiteness, an unactivated rank that merely remains
non-increasing across $C$ can decrease strictly only finitely often, forcing
any infinite suffix to eventually take only equal-rank transitions
$r_i(\widehat X')=r_i(\widehat X)$ and restricting $C$ to its equal-rank
subgraph. In either case, if the restricted subgraph is not already acyclic,
its remaining nontrivial SCCs are refuted recursively by event exclusion or
further ranks.

Formally, let $\mathcal R$ be a finite family of bit-vector ranks, where each
rank $r_i\in\mathcal R$ is defined on a vertex region $R_i\subseteq V$ and is
either unactivated or paired with an activation predicate $\alpha_i$. Writing
$r_i=r_i(\widehat X)$, $r_i'=r_i(\widehat X')$, and
$\beta_=\equiv\beta\land(r_i'=r_i)$, rule \textup{(Rank)}
in~\eqref{eq:basic-rank} applies under
$(\preceq_{\mathrm{lex}},\prec_{\mathrm{lex}})$ to any unactivated
$r_i\in\mathcal R$ with $C\subseteq R_i$, and is extended by two recursive
rank-slicing rules:
{\allowdisplaybreaks
\begin{gather*}
  \frac{\begin{array}{@{}c@{}}
          \forall e\in E_{C,\beta}.\
            (\widehat T_{e,\beta}\land\alpha_i\Rightarrow r_i'\prec_{\mathrm{lex}}r_i)\land
            (\widehat T_{e,\beta}\land\neg\alpha_i\Rightarrow r_i'\preceq_{\mathrm{lex}}r_i)\\[2pt]
          \forall C'\in\SCCp\bigl(\mathcal G\upharpoonright_{(C,\beta\land\neg\alpha_i)}\bigr).\
            (C',\beta\land\neg\alpha_i)\vdash_k\bot
        \end{array}}
       {(C,\beta)\vdash_k\bot}\;\textup{(Act)}
  \\[4pt]
  \frac{\forall e\in E_{C,\beta}.\ \widehat T_{e,\beta}\Rightarrow r_i'\preceq_{\mathrm{lex}}r_i
        \qquad
        \forall C'\in\SCCp\bigl(\mathcal G\upharpoonright_{(C,\beta_=)}\bigr).\
          (C',\beta_=)\vdash_k\bot}
       {(C,\beta)\vdash_k\bot}\;\textup{(Stab)}
\end{gather*}}
for $r_i\in\mathcal R$ with $C\subseteq R_i$, activated by $\alpha_i$ in
\textup{(Act)} and unactivated in \textup{(Stab)}.

\begin{example}
\label{ex:fifo}
In the FIFO of Sect.~\ref{sec:overview}, negating
$\chi_{\mathcal F}\rightarrow\chi$ in~\eqref{eq:fifo-reduced} yields a
single negated clause~\eqref{eq:liveness-terms} in which $\neg\chi$
supplies $\eta_1=y\land\texttt{rst\_n}\land\neg(v[s]\land t=s)$, confining
nontrivial SCCs to \textbf{Behind}, and $\chi_{\mathcal F}$ supplies
$f_{11}=\neg y_{\mathrm{out}}\lor\neg\texttt{rst\_n}\lor\texttt{out\_rdy}$.
The queue distance $r=(s-t)\bmod4$ in Fig.~\ref{fig:fifo-example} decreases only
on a $\mathit{pop}$ transition and leaves $r'=r$ on an initial stalled step
in \textbf{Behind} with $\neg y_{\mathrm{out}}\land\neg\texttt{out\_rdy}$,
where $f_{11}$ already holds via $\neg y_{\mathrm{out}}$, so direct
\textup{(Rank)} on $f_{11}$ would require widening $r$ into
$2r+[\neg y_{\mathrm{out}}]$. Attaching activation $\alpha=\mathit{pop}$ to
$r$ instead applies \textup{(Act)} directly via Fig.~\ref{fig:fifo-example},
restricting \textbf{Behind} from $\beta_0=\eta_1$ to
$\beta_1=\eta_1\land\neg\mathit{pop}$. Along $\beta_1$, $\eta_1$ entails
$\texttt{rst\_n}$ and $\neg(v[s]\land t=s)$, the
invariant~\eqref{eq:fifo-inv} with $y$ gives $v[s]$ and hence $v\neq0$, and
$v\neq0\land\neg\mathit{pop}$ forces $\neg\texttt{out\_rdy}$; thus
$y_{\mathrm{out}}'$ in~\eqref{eq:fifo-history} simplifies to $\top$ and
$f_{11}$ to $\neg y_{\mathrm{out}}$, so a separate one-bit rank
$[\neg y_{\mathrm{out}}]$ discharges $\beta_1$ by \textup{(Rank)}, keeping
the datapath rank independent of assumption history bits.
\end{example}

\subsection{Refutation, Soundness, and Completeness}
\label{sec:refutation}

Because conditions \textup{(L1)} and \textup{(L2)} establish two-sided
equivalences, reactivity reductions also support refuting
$M\models_{\mathcal F}\Phi$. Any execution of $\widehat M_c$ satisfying
$\neg\psi_k$ in~\eqref{eq:liveness-terms} satisfies
$\mathbf G\,c\land\psi_{\mathcal F}\land\neg\psi$, hence
$\chi_{\mathcal F}\land\neg\chi$, and projects to an execution of $M$
satisfying $\mathcal F\land\neg\Phi$.

Formally, a \emph{refutation certificate} for $M\models_{\mathcal F}\Phi$
specifies a reactivity reduction $(Y,\chi,\chi_{\mathcal F})$ of
$(\Phi,\mathcal F)$, a graph $\mathcal G$ over $\widehat M$, a clause
index $k\in\{1,\ldots,K\}$, a prefix edge sequence
$\pi_{\mathrm{pre}}=(e_0,\ldots,e_{m-1})$ of length $m\geq0$, and a
nonempty closed walk $\pi_{\mathrm{cyc}}=(e_m,\ldots,e_{m+n-1})$
of length $n\geq1$. Let $\Pi_{\mathrm{pre}}(\widehat s_0,\widehat s_m)$
hold iff
some execution segment $\widehat s_0\,u_0\cdots\widehat s_m$ satisfies
$\widehat I(\widehat s_0)$ and
$\widehat T_{e_i}(\widehat s_i,u_i,\widehat s_{i+1})$~\eqref{eq:edge-relation}
for all $0\leq i<m$, which reduces to
$\widehat I(\widehat s_0)\land(\widehat s_m=\widehat s_0)$ when $m=0$,
and define the bad-round relation
\begin{multline}
  \Pi_{\mathrm{cyc}}(\widehat s_m,\widehat s_{m+n})=
    \exists\widehat s_{m+1},\ldots,\widehat s_{m+n-1},\,
      u_m,\ldots,u_{m+n-1}.\\
    \bigwedge_{i=m}^{m+n-1}
      \bigl(\widehat T_{e_i}(\widehat s_i,u_i,\widehat s_{i+1})\land
        \eta_k(\widehat s_i,u_i)\bigr)\ \land\
    \bigwedge_{l=1}^{L_k}\bigvee_{i=m}^{m+n-1}f_{kl}(\widehat s_i,u_i),
  \label{eq:bad-round}
\end{multline}
requiring each cycle step to satisfy $\eta_k$ and each
$f_{kl}$ to hold at least once per round.

A concrete lasso witness reaches a state $\widehat s_m$ from an initial state
$\widehat s_0$ along $\pi_{\mathrm{pre}}$ and closes a loop back to the same
state $\widehat s_m$ along $\pi_{\mathrm{cyc}}$:
\[
  \text{(Lasso)}\quad
  \exists\widehat s_0,\widehat s_m\in\widehat{\mathcal S}.\
    \Pi_{\mathrm{pre}}(\widehat s_0,\widehat s_m)\land
    \Pi_{\mathrm{cyc}}(\widehat s_m,\widehat s_m),
\]
so repeating that round yields an infinite execution returning to
$\widehat s_m$ every $n$ steps while maintaining $\eta_k$ continuously and
satisfying each $f_{kl}$ infinitely often, checked via a single
quantifier-free SMT satisfiability query. When
property-irrelevant or long-period state components prevent exact state
repetition within a short unrolling, the certificate may instead supply a
\emph{recurrent-set} predicate~\cite{gupta2008nonterm} $Q(\widehat X)$ satisfying
\begin{align*}
  \text{(Trap)}\quad
  &\bigl(\exists\widehat s_0,\widehat s_m\in\widehat{\mathcal S}.\
    \Pi_{\mathrm{pre}}(\widehat s_0,\widehat s_m)\land
    Q(\widehat s_m)\bigr)\\
  &\quad\land\
  \bigl(\forall\widehat s\in\widehat{\mathcal S}.\
    Q(\widehat s)\Rightarrow
    \exists\widehat s'\in\widehat{\mathcal S}.\
    \Pi_{\mathrm{cyc}}(\widehat s,\widehat s')\land
    Q(\widehat s')\bigr),
\end{align*}
requiring $\pi_{\mathrm{pre}}$ to reach $Q$ and every state in $Q$ to
admit a bad round returning to $Q$. For the safety conjunct $\mathbf G\,a$,
refutation reduces to standard finite-prefix safety falsification reaching
$\neg a$ on $\pi_{\mathrm{pre}}$ (extended by a fair \textup{(Lasso)} or
\textup{(Trap)} suffix under $\chi_{\mathcal F}$ if
$\mathcal F\not\equiv\top$).

Putting both directions together, a \emph{proof certificate}
$\mathsf{Cert}=(Y,\chi,\chi_{\mathcal F},\mathcal G,\mathcal R)$ for
$M\models_{\mathcal F}\Phi$ pairs a reactivity reduction
$(Y,\chi,\chi_{\mathcal F})$ of $(\Phi,\mathcal F)$ with an abstract graph
$\mathcal G$ over $\widehat M$ and a finite family $\mathcal R$ of
bit-vector ranks over $\mathcal G$, and is \emph{valid} if $\mathcal G$
covers $\widehat M_c$, satisfies \textup{(Safe)}, and derives
$(C,\eta_k)\vdash_k\bot$ using $\mathcal R$ for every
$C\in\SCCp(\mathcal G_k)$ reachable from $V_0$ in $\mathcal G$ and every
$k\in\{1,\ldots,K\}$, or via factored SCC refutation in
Appendix~\ref{app:streett}; dually, a refutation certificate is
\emph{valid} if it satisfies \textup{(Lasso)}, supplies $Q$
satisfying \textup{(Trap)}, or refutes $\mathbf G\,a$ on $\pi_{\mathrm{pre}}$.

\begin{theorem}[Soundness and completeness]
\label{thm:soundness}
\label{thm:completeness}
For any finite-state RTL model $M$ and LTL formulas $\Phi,\mathcal F$ over
$AP$: \textup{(i)}~$M\models_{\mathcal F}\Phi$ holds iff
$M\models_{\mathcal F}\Phi$ admits a valid proof certificate, and when it
holds one exists with $\mathcal R=\varnothing$;
\textup{(ii)}~$M\not\models_{\mathcal F}\Phi$ holds iff
$M\models_{\mathcal F}\Phi$ admits a valid refutation certificate, and when
it holds one exists satisfying \textup{(Lasso)}.
\end{theorem}

Soundness combines conservative history extensions~\cite{abadi1991existence},
word-level equivalence in \textup{(L1)}--\textup{(L2)}, and diagram
coverage~\cite{manna1994diagrams,browne1995gvd} with induction on the
SCC-refutation derivation over finite bit-vector rank domains for
\textup{(Act)} and \textup{(Stab)} and round iteration for \textup{(Trap)},
while existential completeness on finite-state $M$ chooses a pure
$\mathbf{GF}/\mathbf{FG}$ reduction with $a=c=\top$ from
Theorem~\ref{thm:logical-completeness} over the reachable state graph of
$\widehat M$ or a state-repeating bad cycle; full proofs appear in
Appendix~\ref{app:proofs}. Canonical reductions and explicit state
graphs establish existence in principle; in practice, source-aligned histories,
predicate regions, and activated bit-vector ranks yield compact symbolic
certificates.

\section{Implementation}
\label{sec:implementation}

\paragraph{Proof interface and refinement loop.}
\tool\ is implemented in Rust and uses Slang to elaborate SystemVerilog and
SVA into a symbolic transition representation, interacting with an untrusted
LLM proposer solely through candidate text artifacts against a read-only
verification workspace. In Stage~1, given only the temporal contract over
uninterpreted propositions $AP$ and per-clock sampling words, the proposer
submits a reactivity-reduction artifact declaring $(Y,\iota,\upsilon)$ and
$(\chi,\chi_{\mathcal F})$, which \tool\ checks for \textup{(L1)} and
\textup{(L2)} via nuXmv's~\cite{cavada2014nuxmv} BDD and IC3 LTL engines,
returning a lasso counterexample word over $AP\cup Y$ upon failure. In Stage~2,
with the verified reduction frozen, the proposer inspects the elaborated RTL,
optionally pre-screens candidates via Verilator simulation, and iteratively
submits a SystemVerilog certificate within a bounded check budget specifying
$\mathcal G,\mathcal R$ or a refutation witness over $Y$, optionally extended
with deterministic RTL ghost state and, in proof mode, state lemmas imported
selectively onto nodes, edges, or ranks (formalized in
Appendix~\ref{app:ghost-lemmas}). At each round, a native SMT portfolio over
Bitwuzla~\cite{niemetz2023bitwuzla}, cvc5~\cite{barbosa2022cvc5}, and
Z3~\cite{demoura2008z3} checks obligations in dependency order
and returns a localized counterexample on the first failure; upon
acceptance, \tool\ re-checks both artifacts from scratch without solver caches.

\paragraph{Initialization.}
\tool\ constructs $I$ from source initialization and an explicitly selected
policy for unspecified storage: language defaults or arbitrary known bit
vectors. A configured startup or reset protocol is executed symbolically, and
its terminal states form the verification boundary, as formalized in
Appendix~\ref{app:initialization}.

\paragraph{Execution and sampling semantics.}
\tool\ lowers clocked RTL under a discrete settled-input model retaining
four-state values, without modeling the full SystemVerilog event queue, into
a global single-step relation $T$ over the verification state $X$, deriving
combinational signals from $X$ and inputs $U$. Each configured clock carries a
phase variable in
$\{0,1,2,3\}$ cycling through $0\to1\to2\to3\to0$, with low level on $\{0,1\}$
and high level on $\{2,3\}$: steps $0\to1$ and $2\to3$ model plateaus where
external inputs may change and combinational logic settles, and $1\to2$
and $3\to0$ model rising and falling edges across which synchronous inputs
hold stable. Across multiple clocks, each global step advances at least one
clock's phase; independent domains interleave nondeterministically under
explicit clock-progress premises, while rate-bounded domains add an
auxiliary edge-gap counter bounding reference-clock edges
between consecutive child-clock edges to a configured interval. Under
four-state SVA semantics~\cite{ieee1800sv}, a Boolean condition holds iff it
evaluates to known~$1$, so $\mathsf X/\mathsf Z$ falsifies both a condition and
its four-state negation, while every bit-vector rank component must evaluate to
known $0/1$ bits at both transition endpoints.

Section~\ref{sec:method} aligns each transition with one word position; on
clocked RTL, an assertion with sampling event $\kappa(\widehat X,U)$ observes only
$\kappa$-steps, requiring $\mathbf{GF}\,\kappa$ from the clock schedule or an
explicit premise so the sampled word is infinite. Accordingly, updates to the
history variables $Y$, sampled constraints, and recurrence or rank-descent
triggers apply only on $\kappa$-steps, while intervening non-sampling steps
hold $Y$ unchanged and need only keep ranks non-increasing; cross-clock assumptions are
reduced at their respective sampling events and enforced on
$\widehat M$.

\section{Evaluation}
\label{sec:evaluation}

Our evaluation addresses two research questions: \textbf{RQ1}, how \tool\
compares against symbolic RTL liveness verifiers across parameterized counter
kernels, standalone RTL modules, and multi-module designs; and \textbf{RQ2},
how compact and efficiently checkable the generated certificates are, and how
the certificate mechanisms and diagnostic feedback contribute across structural
tiers.

\subsection{Experimental Setup}
\label{sec:eval-setup}

\paragraph{Benchmarks.}
Table~\ref{tab:eval-benchmarks} summarizes our $340$-task SystemVerilog corpus,
partitioned by elaborated RTL module hierarchy, excluding SVA verification
harnesses, into three structural tiers, with the per-repository breakdown in
Appendix~\ref{app:benchmarks}. \textsc{Counter Kernels} comprises $219$
single-module tasks from \textsc{NeuralMC}~\cite{giacobbe2024neuralmc} varying
counter periods up to $2^{32}$ cycles. \textsc{Standalone Modules} comprises
$20$ single-module RTL controllers such as arbiters and page-table walkers,
and \textsc{Multi-Module Designs} comprises $101$ hierarchical IP cores and
subsystems such as cache controllers and cryptographic engines. All $219$
counter kernels are single-clock two-state designs; among the $121$ standalone
and multi-module tasks, $82$ require multi-step startup sequences, $21$ exhibit
inter-process blocking-assignment races, $15$ involve four-state
$\mathsf X/\mathsf Z$ initialization or propagation, $12$ span asynchronous or
rate-bounded multi-clock domains, and $16$ are refutation tasks requiring
certified infinite counterexample witnesses.

\begin{table}[t]
\caption{Overview of the $340$-task RTL liveness corpus by tier; scale columns report $\text{median}/\text{max}$.}
\label{tab:eval-benchmarks}
\centering
\scriptsize
\renewcommand{\arraystretch}{1.16}
\setlength{\tabcolsep}{2.7pt}
\begin{tabular}{lccccccl}
\hline
\rowcolor{hdrbg}Structural tier & Tasks & Mods & Files & RTL LoC & Regs & State bits & Representative designs \\
\hline
\textsc{Counter Kernels}      & 219 & $1/1$   & $1/1$   & $24/103$            & $4/9$    & $21/52$            & Timers, PWM, serial I/O \\
\textsc{Standalone Modules}   &  20 & $1/1$   & $7/12$  & $712/2574$          & $6/56$   & $142/1202$         & FIFOs, arbiters, PTW, divider \\
\textsc{Multi-Module Designs} & 101 & $11/49$ & $24/80$ & $3532/12.3\text{k}$ & $27/766$ & $202/1.28\text{M}$ & Caches, CDC, xbars, ECC/PQC \\
\hline
\rowcolor{sumrowbg}\textbf{All Benchmarks} & \textbf{340} & $\mathbf{1/49}$ & $\mathbf{1/80}$ & $\mathbf{44/12.3}$\textbf{k} & $\mathbf{5/766}$ & $\mathbf{27/1.28}$\textbf{M} & \textbf{Full SystemVerilog corpus} \\
\hline
\end{tabular}
\end{table}

\paragraph{Compared tools and environment.}
We evaluate \tool\ against four publicly available symbolic liveness
configurations: \texttt{nuXmv-klive}, bit-level IC3
$k$-liveness~\cite{bradley2011ic3,claessen2012kliveness} in
nuXmv~$2.2.0$~\cite{cavada2014nuxmv}; \texttt{nuXmv-rlive}, bit-level IC3
recursive shoal blocking (\texttt{rlive})~\cite{xia2024rlive} in nuXmv~$2.2.0$;
\texttt{SBY}, SymbiYosys with ABC's \texttt{suprove} liveness
portfolio~\cite{brayton2010abc}; and \texttt{EBMC}~$6.2$~\cite{mukherjee2015ebmc}
BDD LTL model checking (Appendix~\ref{app:benchmarks} additionally reports
word-level IC3 $k$-liveness in nuXmv). Our harness lowers SystemVerilog tasks
and SVA contracts through Yosys~\cite{wolf2013yosys} with a Slang frontend into
RTLIL for \texttt{SBY} and AIGER for \texttt{nuXmv-klive} and
\texttt{nuXmv-rlive}; \texttt{EBMC} ingests SystemVerilog directly, and
tasks outside a backend's supported fragment are marked unsupported.
Experiments ran on an AMD Ryzen~9 5950X with $16$ cores and $128$\,GiB RAM
under Ubuntu~23.04, enforcing an $1800$\,s wall-clock limit per task and a
$16$\,GiB RSS cap per baseline process. \tool\ pairs OpenAI Codex
CLI~$0.161.0$ on \texttt{gpt-6.2-sol}\footnote{On a few refutation tasks where
counterexample construction triggers OpenAI's automated cybersecurity
safeguard, search falls back to \texttt{gpt-6.1-sol}.} with nuXmv~$2.2.0$ for
Stage~1, Verilator candidate pre-screening, and a native Stage-2 portfolio
over Bitwuzla~$0.9.1$~\cite{niemetz2023bitwuzla},
cvc5~$1.4.2$~\cite{barbosa2022cvc5}, and Z3~$5.3.2$~\cite{demoura2008z3} under
a $60$\,s per-query timeout and $4$\,GiB per-worker RSS cap.

\subsection{RQ1: Verification and Refutation Performance}
\label{sec:eval-performance}

\begin{figure}[!t]
\centering
\includegraphics[width=\textwidth]{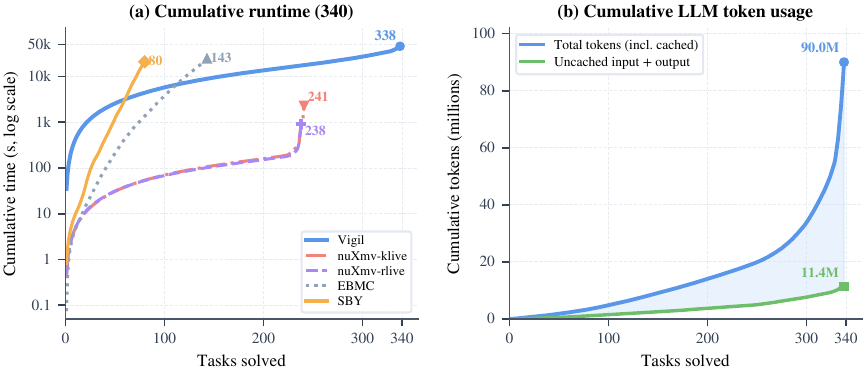}
\caption{Verification performance and token cost: (a) cumulative wall-clock
runtime versus tasks solved across all $340$ benchmarks; (b) cumulative LLM token
usage across the $338$ resolved tasks.}
\label{fig:eval-performance}
\end{figure}

Table~\ref{tab:eval-main} and Fig.~\ref{fig:eval-performance} summarize
verification performance and LLM token cost. Overall, \tool\ resolves $338$ of
$340$ tasks, comprising $322$ proofs and $16$ certified refutations, with a
median runtime of $81.7$\,s and a $90$th-percentile runtime of $253.5$\,s,
while the remaining two multi-module tasks time out at $1800$\,s. Across the
boundary between \textsc{Standalone Modules} and \textsc{Multi-Module Designs},
baseline resolution drops from at most $75.0\%$ to $7.9\%$, reflecting two root
causes: restricted RTL semantic support in baseline frontends and algorithmic
scaling bottlenecks on supported tasks.

\paragraph{Semantic frontend coverage.}
The primary source of baseline failures on multi-module RTL is frontend
lowering. Yosys restricts \texttt{SBY}, \texttt{nuXmv-klive}, and
\texttt{nuXmv-rlive} to a race-free two-state fragment, excluding $3$ of $20$
standalone tasks and $73$ of $101$ multi-module tasks due to inter-process
blocking-assignment races, four-state $\mathsf X/\mathsf Z$ initialization or
propagation, SystemVerilog or SVA syntax outside Yosys's open-source formal
frontend such as \texttt{interface}, \texttt{always\_latch}, and
\texttt{\#\#[1:\$]} sequences, or JasperGold-style CDC clock-rate constraints.
Similarly, \texttt{EBMC} rejects $177$ tasks across the corpus due to
multi-clock domains, multi-step startup sequences, or asynchronous resets.

\begin{table}[!t]
\caption{Tasks solved and resolution rates across the $340$ RTL liveness benchmarks.}
\label{tab:eval-main}
\centering
\scriptsize
\renewcommand{\arraystretch}{1.30}
\setlength{\tabcolsep}{4.8pt}
\begin{tabular}{lcccccc}
\hline
\rowcolor{hdrbg}Structural tier & Tasks & \tool & \texttt{nuXmv-klive} & \texttt{nuXmv-rlive} & \texttt{SBY} & \texttt{EBMC} \\
\hline
\rule{0pt}{2.6ex}\textsc{Counter Kernels}             & 219 & \champ{219 (100\%)}  & \champ{219 (100\%)} & \champ{219 (100\%)} & 57 (26.0\%) & 141 (64.4\%) \\
\textsc{Standalone Modules}                           &  20 &  \champ{20 (100\%)}  &  15 (75.0\%)        &  13 (65.0\%)        & 15 (75.0\%) &   2 (10.0\%) \\
\textsc{Multi-Module Designs}\rule[-1.05ex]{0pt}{0pt} & 101 &  \champ{99 (98.0\%)} &   7 (6.9\%)         &   6 (5.9\%)         &  8 (7.9\%)  &   0 (0.0\%)  \\
\hline
\rowcolor{sumrowbg}\rule{0pt}{2.6ex}\textbf{Total}\rule[-1.05ex]{0pt}{0pt} & \textbf{340} & \champ{338 (99.4\%)} & 241 (70.9\%) & 238 (70.0\%) & 80 (23.5\%) & 143 (42.1\%) \\
\hline
\end{tabular}
\end{table}

\begin{figure}[t]
\centering
\includegraphics[width=0.82\textwidth]{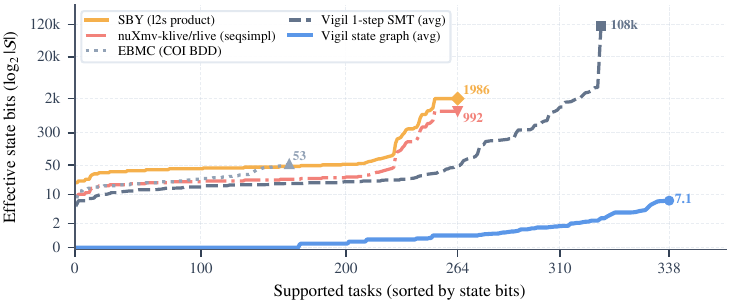}
\caption{Sorted state-space bit-width ($\log_2|\mathcal S|$) across supported
tasks under cone-of-influence (\texttt{COI}), liveness-to-safety (\texttt{l2s}),
and sequential (\texttt{seqsimpl}) slicing versus \tool's mean single-step SMT
cones and abstract graphs.}
\label{fig:eval-statespace}
\end{figure}

\paragraph{Algorithmic scalability.}
Even on the $264$ Yosys-supported tasks, where \tool\ resolves all $28$
multi-module designs ($100\%$) versus $8$ ($28.6\%$) for \texttt{SBY}, $7$
($25.0\%$) for \texttt{nuXmv-klive}, and $6$ ($21.4\%$) for
\texttt{nuXmv-rlive}, the baselines face steep state explosion
(Fig.~\ref{fig:eval-performance}a) as sliced state width jumps across the
standalone-to-multi-module boundary (Fig.~\ref{fig:eval-statespace}), from
means of $139$ to $597$ bits in AIGER (\texttt{nuXmv-klive} and
\texttt{nuXmv-rlive}) and $281$ to $1198$ in \texttt{SBY}. Without abstraction,
\texttt{EBMC}'s symbolic Emerson--Lei fixpoint
iteration~\cite{emerson1987modalities} over monolithic state BDDs blows up
exponentially as counter widths grow. Like \tool, the three IC3 engines avoid
explicit state enumeration by reducing liveness to inductive safety reasoning,
yet construct that abstraction bottom-up inside IC3/PDR~\cite{bradley2011ic3}
over the flat bit-level circuit. In \texttt{SBY},
liveness-to-safety~\cite{biere2002l2s} detects counterexample lassos via an
auxiliary frozen snapshot of $X$: this doubles the state width and couples all
bits of $X$ in a global equality check, defeating local clause learning on deep
counters and controllers. \texttt{nuXmv-klive} avoids state doubling via
$k$-liveness~\cite{claessen2012kliveness}, bounding bad-event recurrences to at
most $k$ so that freezing irreversible bit transitions collapses all $219$
isolated counter kernels at $k=1$. \texttt{nuXmv-rlive} instead applies
recursive shoal blocking~\cite{xia2024rlive}, using nested IC3 reachability
queries to block strongly connected regions (\emph{shoals}) of states that can
revisit a bad event rather than counting visits linearly.

Across multi-module designs, however, both bit-level IC3 engines stall once
coupled cones exceed roughly $150$--$200$ state bits. In \texttt{nuXmv-klive},
cyclic cross-module handshakes re-enable bad events across rounds, forcing $k$
and frame depth to grow until no multi-module proof succeeds above $201$ bits.
Blocking recurrent regions lets \texttt{nuXmv-rlive} prove one $992$-bit
Caliptra ECC task where \texttt{nuXmv-klive} and \texttt{SBY} time out, yet
nested-IC3 shoal search over bit-blasted logic times out on three standalone
modules and two PULP CDC handshakes proved by \texttt{nuXmv-klive}, as well as
$22$ of $28$ supported multi-module tasks once word-level invariants fragment
into clauses. \tool\ instead specifies the abstraction declaratively via history
variables, a coarse graph averaging $1.0$ to $1.6$ bits, and scoped invariants
and activated ranks, reducing checking to single-step SMT queries over
bit-vectors and arrays without frame-level invariant or shoal search.

\paragraph{LLM token cost.}
Figure~\ref{fig:eval-performance}b tracks \tool's cumulative LLM token
consumption across the $338$ resolved tasks, ordered by per-task token cost.
In total, \tool\ consumes $90.0\text{M}$ tokens across all $338$ tasks, with a
per-task median of $95.3\text{k}$ tokens: $87.5\text{k}$ on \textsc{Counter
Kernels}, $108.5\text{k}$ on \textsc{Standalone Modules}, and $378.7\text{k}$
on \textsc{Multi-Module Designs}. Prefix caching serves $88.4\%$ of input
tokens, reducing cumulative uncached input and output tokens to
$11.4\text{M}$, with a per-task median of $23.2\text{k}$; the first $300$
resolved tasks together consume $33.8\text{M}$ total tokens and $7.4\text{M}$
uncached and output tokens, while multi-round refinement on complex
multi-module designs accounts for the upper tail.

\subsection{RQ2: Certificate Analysis and Synthesis Dynamics}
\label{sec:eval-certificates}

\paragraph{Certificate compactness and checking time.}
Across all $338$ resolved tasks, certificates remain compact (see
Appendix~\ref{app:fifo-cert} for Fig.~\ref{fig:fifo-example}), with an overall
median of $23$ SVA lines and tier medians of $21$, $34$, and $51$ lines; $90\%$
of certificates stay within $66$ lines, $7$ history bits, $6$ lemmas, $4$
nodes, and $2$ ranks, while the upper tail scales to $504$ lines, $73$ lemmas,
and $361$ edges on deep multi-module protocols. Independent certificate checking
runs orders of magnitude faster than end-to-end certificate search, averaging
$0.44$\,s for reduction checking and $4.27$\,s for full certificate checking
against $135.5$\,s for end-to-end search.
Agentic RTL inspection, simulation pre-screening, and iterative LLM refinement
therefore account for nearly all end-to-end runtime.

\begin{figure}[tb]
\centering
\includegraphics[width=\textwidth]{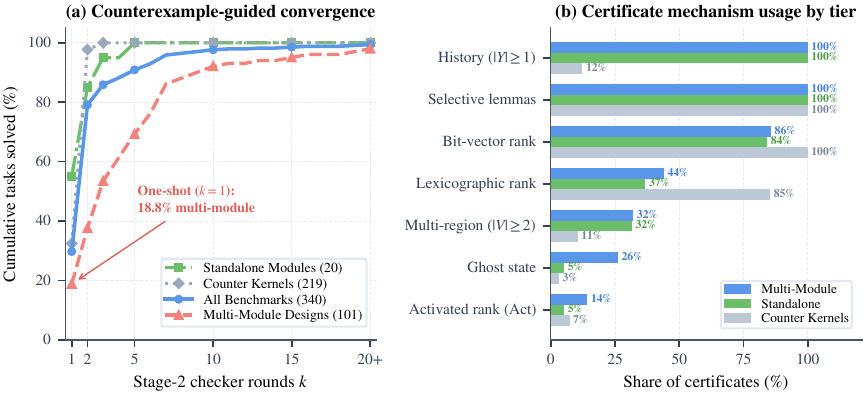}
\caption{Refinement dynamics and certificate-mechanism utilization by tier:
(a) cumulative share of tasks resolved across Stage-2 rounds~$k$; (b) share of
certificates using each certificate mechanism over resolved ($219,20,99$,
Stage~1) or proved ($219,19,84$, Stage~2) tasks.}
\label{fig:eval-mechanisms}
\end{figure}

\paragraph{Certificate mechanism utilization and diagnostic convergence.}
Figure~\ref{fig:eval-mechanisms}b reveals two structural transitions across the
three benchmark tiers. First, between synthetic \textsc{Counter Kernels} and
real-world RTL across both \textsc{Standalone Modules} and \textsc{Multi-Module
Designs}, Stage-1 history utilization jumps from $12.3\%$ to $100\%$ while
multi-region graphs triple from $10.5\%$ to roughly one-third of proofs: realistic
temporal contracts interleave past obligations and fairness premises with
hardware execution, meaning that without history extensions encoding past
temporal dependencies in Boolean state upfront, the abstract proof graph would inevitably
couple the temporal state machine directly into its node partition. Second,
across the standalone-to-multi-module boundary, history and multi-region rates
plateau, while ghost state rises from $5.3\%$ to $26.2\%$ and activated ranking
\textup{(Act)} from $5.3\%$ to $14.3\%$. These mechanisms concentrate in
complex subsystems such as pipelined cache miss units and AXI interconnects:
the one-third of multi-module proofs using them average $5.0\times$ larger RTL
state spaces, require $3.1\times$ more inductive lemmas, and account for every
proof exceeding $10$ lemmas. By tracking pending cross-module
transactions in ghost state and slicing stalled subgraphs via \textup{(Act)},
the calculus verifies deep subsystems while keeping over two-thirds of real-world
proofs on a single abstract region.

Figure~\ref{fig:eval-mechanisms}a further explains why closed-loop diagnostic
refinement is central to scalability. Because Stage~1 reasons purely over
uninterpreted propositions $AP$, $337$ of $340$ ($99.1\%$) temporal reductions
validate on the first check. One-shot Stage-2 proposals solve only
$19$ of $101$ ($18.8\%$) \textsc{Multi-Module Designs}, yet iterative checking
reaches $93$ ($92.1\%$) within $10$ rounds and $99$ ($98.0\%$) overall.
Obligation-local counterexamples, such as unreachable four-state
$\mathsf X/\mathsf Z$ valuations or stalling SCC steps, drive this convergence
by turning failed checks into targeted lemma or rank updates while preserving
verified obligations. Mode switches between proof and refutation during counterexample-guided search
likewise occur exclusively on \textsc{Multi-Module Designs}, appearing in $23$
of $101$ ($22.8\%$) multi-module tasks and never in counter kernels or
standalone modules: uniting proof and refutation in one calculus makes
refinement self-correcting when property truth is unknown, letting
checker diagnostics turn \texttt{UNSAT} reachability of suspected stalls
into inductive invariants or persistent lemma counterexamples into
certified \textup{(Lasso)} and \textup{(Trap)} refutations.

\paragraph{Failure analysis on unresolved tasks.}
Both unresolved tasks validate Stage~1 on the first check and time out during
Stage-2 search under the $1800$\,s budget. On the $20$-module, $350$-register \textsc{PULP} AXI
crossbar, for example, tracking per-ID in-flight transactions and round-robin
arbitration state across all crossbar stages requires over $1000$ SVA lines and
$144$ SMT obligations per check, so search reaches the $1800$\,s cap at
round~$8$ with $118$ obligations proved before converging to a proof at
$2401.8$\,s under an extended budget.

\section{Related Work}
\label{sec:related-work}

\paragraph{Deductive temporal verification and ranking functions.}
To verify LTL properties without state-space unrolling, Manna and Pnueli
introduced temporal verification diagrams~\cite{manna1994diagrams}, extended to
generalized verification diagrams (GVDs)~\cite{browne1995gvd} with Streett-like
edge acceptance~\cite{streett1982propositional} and to deductive model checking
(DMC)~\cite{sipma1999dmc}, which iteratively refines system--tableau product
graphs and dual falsification diagrams via local checks. Yet both keep temporal
tracking inside the graph topology and rely on interactive node splitting and
user-supplied ranks. Combining the Manna--Pnueli reactivity
hierarchy~\cite{lichtenstein1985glory,manna1990hierarchy} with Abadi and
Lamport's deterministic history variables~\cite{abadi1991existence} encodes
past temporal dependencies in state, yet automatic normalization can incur
exponential blowup~\cite{esparza2024normalization} and offers no canonical
choice of history predicates and LTL reformulations that remain intelligible to
downstream invariant and ranking proofs. \tool\ addresses both by
exposing reactivity reduction as a design-independent certificate interface:
certificates supply compact, semantically aligned history extensions and
reactivity rewritings over $AP$, verified on words independently of
$M$, stripping $\omega$-automaton acceptance from $\mathcal G$ while
supporting dual \textup{(Lasso)} and \textup{(Trap)} refutations.

With temporal acceptance stripped from $\mathcal G$, proving liveness on the
resulting graph shifts to well-founded progress arguments over its strongly
connected components: extending diagram edge
orders~\cite{manna1994diagrams,browne1995gvd}, subsequent termination and
liveness methods
lift progress measures to disjunctively well-founded transition
invariants~\cite{podelski2004transition}, synthesized lexicographic linear
rankings~\cite{bradley2005linear}, and relational rankings or temporal-lemma
decompositions~\cite{mcmillan2024scale}. Unlike frameworks that check
disjunctive transition relations globally or require hand-crafted relational
rankings, fairness decompositions, or sub-diagrams, \tool\ certificates
specify declarative activated bit-vector ranks, and the checker
performs subgraph slicing \textup{(Act)} and equal-rank stabilization
\textup{(Stab)} in place.

\paragraph{Automata-theoretic, symbolic, and LLM-guided verification.}
Beyond deductive diagrams, automated LTL verification splits between
automata-theoretic emptiness engines and symbolic reachability-based model
checkers, both of which search over a synchronous product of the system and
the negated specification. Automata-theoretic translators such as Delag~\cite{mueller2017delag}
compile temporal formulas into deterministic transition-colored automata
with Emerson--Lei acceptance~\cite{emerson1987modalities}, and platforms
such as Spot~\cite{duret2022spot} decide emptiness by graph-theoretic SCC
and acceptance-color pruning~\cite{baier2019emptiness} without data-level
ranking functions; while efficient over small propositional alphabets,
explicit product exploration explodes once a design incorporates wide
bit-vector datapaths. Symbolic model checkers such as
nuXmv~\cite{cavada2014nuxmv} avoid explicit state enumeration by encoding
the synchronous product symbolically, discharging fair-cycle absence
through safety backends such as IC3~\cite{bradley2011ic3} or word-level
engines~\cite{goel2019rtl,mann2021pono} via liveness-to-safety
reductions~\cite{biere2002l2s}, $k$-liveness event
counting~\cite{claessen2012kliveness}, rlive recursive shoal
blocking~\cite{xia2024rlive}, or infinite-state predicate abstraction with
well-founded relations~\cite{daniel2016alphal2s,cimatti2025rlive}, with
recent certifying extensions emitting counter-free propositional witness
circuits~\cite{froleyks2026liveness} or shoal-derived deductive proofs
checked in PVS~\cite{sindoni2026certifying}. When progress is governed by
wide counters or deep sequential pipelines, however, saved-state,
event-counting, and shoal-blocking reductions can incur steep growth in
solver effort and witness size. \tool\ confines symbolic LTL product
checking to where it excels, invoking nuXmv solely over the formula alphabet
$AP$ during reactivity reduction, and replaces system-level product reductions
with single-step word-level SMT queries over source-level region invariants and
bit-vector ranks that avoid unrolling to the counter depth.

This architectural split also clarifies what matters when combining formal
verification with machine learning and LLMs. Learning-based liveness tools
such as NeuralMC~\cite{giacobbe2024neuralmc} train automaton-indexed neural
ranking certificates over a synchronous SystemVerilog--B\"uchi product,
while recent LLM-assisted RTL frameworks target abstraction for
safety-property checking~\cite{yan2026neuroabs}, candidate property and
helper-assertion generation~\cite{orenes2023autosva2}, or
invariant-candidate prioritization within specification
synthesis~\cite{godbole2025pycaliper}, leaving temporal liveness
verification to conventional model-checking backends without rethinking how
LLMs can address the core scalability bottleneck of complex temporal proofs
on realistic designs. Scaling temporal verification requires decomposing
monolithic trajectory search into semantic state abstractions and local
progress arguments, a task where product-space solvers stall over low-level
encodings yet LLMs excel by interpreting source designs and specifications
directly. \tool\ co-designs its certificate calculus around this capability:
certificates remain in the source-level state vocabulary augmented only by
compact Boolean histories, while the checker absorbs combinatorial temporal
and graph decomposition and returns localized, semantically legible
counterexamples to drive closed-loop refinement.

\section{Conclusion}
\label{sec:conclusion}

We presented \tool, a deductive certificate framework for verifying and
refuting full-LTL properties of RTL designs. Using reactivity normal form over
deterministic Boolean history variables as a formula-level certificate
interface, \tool\ reduces arbitrary LTL contracts to bad-cycle
elimination on coarse predicate graphs with activated bit-vector ranking
functions and dual lasso or recurrent-set witnesses. Coupled with an LLM-driven
counterexample-guided loop outside a trusted checker, \tool\ resolves
$338$ of $340$ SystemVerilog liveness benchmarks, including $99$ of $101$
multi-module designs.

\bibliographystyle{splncs04}
\bibliography{main}

\clearpage
\appendix
\renewcommand{\theHsection}{\Alph{section}}
\section{Proofs}
\label{app:proofs}

This appendix proves the results of Sect.~\ref{sec:method}. Throughout,
$w=\sigma_0\sigma_1\cdots$ denotes a word over $2^{AP}$ and
$\widehat w=\widehat\sigma_0\widehat\sigma_1\cdots$ its extension by a
history extension $Y$ over $AP$. We write $y_t$ for the truth value of
$y\in\widehat\sigma_t$.

\subsection{History Extensions and Reactivity Reduction}

\begin{lemma}[Conservative extension]
\label{lem:app-lifting}
Projection onto $X\cup U$ maps $\Runs(\widehat M)$ bijectively onto
$\Runs(M)$, and along the unique lift $\widehat\rho$ of any
$\rho\in\Runs(M)$, the valuation of $AP\cup Y$ at step~$t$ equals
$\widehat\sigma_t$ of $\widehat{w_\rho}$.
\end{lemma}

\begin{proof}
For any execution $\rho=s_0u_0s_1u_1\cdots\in\Runs(M)$, setting
$y_0=\iota(y)$ and $y_{t+1}=\upsilon_y(s_t,u_t,\bar y_t)$ for $t\geq0$
defines the unique sequence satisfying $\widehat I$ initially and
$\widehat T$ at
every step, because $\widehat T$ conjoins $T$ with functional equations
for $Y'$. Conversely, $\widehat I$ and $\widehat T$ entail $I$ and $T$,
so projecting onto $X\cup U$ maps $\Runs(\widehat M)$ onto $\Runs(M)$
bijectively. Because each $\upsilon_y$ depends only on $AP\cup Y$, the
same update rule defines $\widehat w$ uniquely from $w$, and induction on
$t$ shows that the valuation of $AP\cup Y$ along the lift $\widehat\rho$
of $\rho$ equals $\widehat\sigma_t$ of $\widehat{w_\rho}$.
\end{proof}

\begin{proof}[of Theorem~\ref{thm:logical-completeness}]
Apply Theorem~\ref{thm:reactivity} to obtain past formulas $p_i,q_i$ for
$\Phi$ and $p'_j,q'_j$ for $\mathcal F$ over
$\{p,\neg,\land,\mathbf Y,\mathbf S\}$. Let $\mathit{Cl}$ collect every
subformula of the form $\mathbf Y\vartheta$, together with
$\mathbf Y(\alpha\,\mathbf S\,\beta)$ for each subformula
$\alpha\,\mathbf S\,\beta$, across both normal forms, so $|\mathit{Cl}|$
is at most the number of distinct $\mathbf Y$- and $\mathbf S$-subformulas.
Introduce a variable $y_\eta\in Y$ with $\iota(y_\eta)=\bot$ for each
$\eta=\mathbf Y\vartheta\in\mathit{Cl}$. For every past formula $\gamma$
whose $\mathbf Y$- and $\mathbf S$-subformulas yield entries in
$\mathit{Cl}$, define a Boolean expression $e(\gamma)$ over $AP\cup Y$
structurally by $e(p)=p$ for $p\in AP$, $e(\neg\gamma)=\neg e(\gamma)$,
$e(\alpha\land\beta)=e(\alpha)\land e(\beta)$,
$e(\mathbf Y\vartheta)=y_{\mathbf Y\vartheta}$, and
$e(\alpha\,\mathbf S\,\beta)=e(\beta)\lor\bigl(e(\alpha)\land
y_{\mathbf Y(\alpha\,\mathbf S\,\beta)}\bigr)$, and set
$\upsilon_{y_{\mathbf Y\vartheta}}=e(\vartheta)$. We prove by induction
on $t\geq0$ that $(y_{\mathbf Y\vartheta})_t\iff
w,t\models\mathbf Y\vartheta$ for all $\mathbf Y\vartheta\in\mathit{Cl}$,
from which structural induction on $\gamma$ using
$w,t\models\alpha\,\mathbf S\,\beta\iff w,t\models\beta\lor(\alpha\land
\mathbf Y(\alpha\,\mathbf S\,\beta))$ immediately yields
\begin{equation}
  \widehat\sigma_t\models e(\gamma)\iff w,t\models\gamma.
  \label{eq:app-unfolding}
\end{equation}
At $t=0$, both $(y_{\mathbf Y\vartheta})_0$ and
$w,0\models\mathbf Y\vartheta$ are false. Given the claim at $t$,
\eqref{eq:app-unfolding} on $\vartheta$ gives
$(y_{\mathbf Y\vartheta})_{t+1}\iff\widehat\sigma_t\models e(\vartheta)
\iff w,t\models\vartheta\iff w,t+1\models\mathbf Y\vartheta$. Setting
$\chi=\bigwedge_i(\mathbf{GF}\,e(p_i)\lor\mathbf{FG}\,e(q_i))$ and
$\chi_{\mathcal F}=\bigwedge_j(\mathbf{GF}\,e(p'_j)\lor\mathbf{FG}\,e(q'_j))$
with $a=c=\top$,~\eqref{eq:app-unfolding} establishes (L1) and (L2) for
every $w\in(2^{AP})^\omega$.
\end{proof}

\subsection{Reactivity Reduction Schemas}

\begin{proposition}[Correctness of \rulename{Next}, \rulename{Resp}, and \rulename{Until}]
For every $w\in(2^{AP})^\omega$:
(i) with $h'=p$ and $\iota(h)=\bot$,
$\widehat w\models\mathbf G(h\rightarrow q)\iff
w\models\mathbf G(p\rightarrow\mathbf Xq)$;
(ii) with $y'=(p\lor y)\land\neg q$ and $\iota(y)=\bot$,
$\widehat w\models\mathbf{GF}(\neg y\lor q)\iff
w\models\mathbf G(p\rightarrow\mathbf Fq)$;
(iii) with $y'=(p\lor y)\land\neg r$ and $\iota(y)=\bot$,
$\widehat w\models\mathbf G((p\lor y)\land\neg r\rightarrow q)\land
\mathbf{GF}(\neg y\lor r)\iff
w\models\mathbf G(p\rightarrow q\,\mathbf U\,r)$.
\end{proposition}

\begin{proof}
For~(i), $h_0=\bot$ makes $h_0\rightarrow q_0$ true, and for $t=i+1\geq1$
we have $h_{i+1}\iff p_i$, so $(h_{i+1}\rightarrow q_{i+1})\iff
(p_i\rightarrow q_{i+1})$.

For~(ii), induction on $t\geq0$ shows $y_t$ iff some $i<t$ satisfies
$p_i$ and $\neg q_j$ holds for all $j\in[i,t)$: $y_0=\bot$ matches the
empty range $i<0$, and $y_{t+1}\iff(p_t\lor y_t)\land\neg q_t$ splits
into $i=t$ and $i<t$. If $p_i$ holds and $q_t$ fails for all $t\geq i$,
then $y_t$ holds for all $t>i$, falsifying $\mathbf{GF}(\neg y\lor q)$
on $\widehat w$. Conversely, if $y_t\land\neg q_t$ holds for all
$t\geq t_0$, then $y_{t_0}$ witnesses some $i<t_0$ with $p_i$ and no $q$
at or after $i$, violating $\mathbf G(p\rightarrow\mathbf Fq)$ on $w$.

For~(iii), the same induction on $y$ gives $y_t$ iff some $i<t$
satisfies $p_i$ with no $r$ in $[i,t)$, and~(ii) establishes that
$\mathbf{GF}(\neg y\lor r)$ holds on $\widehat w$ iff every $p_i$ is
followed by some $r_{t\geq i}$. Under that eventuality, let
$t^*(i)\geq i$ be the least index with $r_{t^*(i)}$ whenever $p_i$
holds: a position $t$ satisfies $(p_t\lor y_t)\land\neg r_t$ iff
$i\leq t<t^*(i)$ for some $i$ with $p_i$, so
$\mathbf G((p\lor y)\land\neg r\rightarrow q)$ holds on $\widehat w$ iff
$q_t$ holds on $[i,t^*(i))$ for every such $i$.
\end{proof}

\subsection{Abstract Graph Proofs and Completeness}

\begin{lemma}[SCC confinement]
\label{lem:scc}
Every infinite path $\pi=e_0e_1\cdots$ in a finite directed multigraph
has a suffix confined to a single nontrivial SCC $C$, and every edge
occurring infinitely often along $\pi$ belongs to $C$.
\end{lemma}

\begin{proof}
Edges occurring only finitely often are exhausted before some index $N$.
All vertices visited from $N$ onward are mutually reachable along $\pi$
and thus lie in one SCC $C$, which is nontrivial because it contains the
subsequent edges.
\end{proof}

\begin{lemma}[Execution coverage]
\label{lem:app-coverage}
If $\mathcal G$ covers $\widehat M_c$, every execution of $\widehat M_c$
is the concrete trace of some symbolic graph execution.
\end{lemma}

\begin{proof}
Given an execution $\widehat s_0\,u_0\,\widehat s_1\cdots$ of
$\widehat M_c$, (Init) selects $v_0\in V_0$ with $P_{v_0}(\widehat s_0)$,
and for each $t\geq0$, (Cons) selects an outgoing edge
$e_t:v_t\to v_{t+1}$ satisfying $g_{e_t}(\widehat s_t,u_t)$ and
$P_{v_{t+1}}(\widehat s_{t+1})$, hence
$\widehat T_{e_t}(\widehat s_t,u_t,\widehat s_{t+1})$.
\end{proof}

\begin{proof}[of Theorem~\ref{thm:soundness}]
For a valid proof certificate, fix $k\in\{1,\ldots,K\}$. We first show by
structural induction on a derivation of $(C,\beta)\vdash_k\bot$ that no
symbolic graph execution has a suffix
$(e_t,\widehat s_t,u_t)_{t\geq N}$ in $C$ satisfying
$\widehat T_{e_t,\beta}(\widehat s_t,u_t,\widehat s_{t+1})$ for all
$t\geq N$ while satisfying each $f_{kl}$ ($1\leq l\leq L_k$) infinitely
often. Under \textup{(Evt)}, some $f_{kl}$ is false at every step
$t\geq N$, contradicting its recurrence. Under \textup{(Rank)}, every
$t\geq N$ satisfies
$r_i(\widehat s_{t+1})\preceq_{\mathrm{lex}}r_i(\widehat s_t)$ over the
finite tuple domain of $r_i$, with strict descent infinitely often on
$f_{kl}$, which is impossible since $\prec_{\mathrm{lex}}$ is well-founded
on a finite set. Under \textup{(Stab)}, the
$\preceq_{\mathrm{lex}}$-non-increasing sequence
$(r_i(\widehat s_t))_{t\geq N}$ over that finite domain stabilizes from
some $N_1\geq N$ onward, so $\beta_=(\widehat s_t,u_t,\widehat s_{t+1})$
holds for all $t\geq N_1$, placing $e_t$ in
$\mathcal G\upharpoonright_{(C,\beta_=)}$; Lemma~\ref{lem:scc} confines a
suffix $t\geq N_2\geq N_1$ to some
$C'\in\SCCp\bigl(\mathcal G\upharpoonright_{(C,\beta_=)}\bigr)$,
contradicting the induction hypothesis on $(C',\beta_=)\vdash_k\bot$.
Under \textup{(Act)}, every $t\geq N$
satisfies $r_i(\widehat s_{t+1})\preceq_{\mathrm{lex}}r_i(\widehat s_t)$
with strict descent whenever $\alpha_i(\widehat s_t,u_t)$ holds; finiteness
of the tuple domain bounds $\alpha_i$ to finitely many steps, so
$\neg\alpha_i(\widehat s_t,u_t)$ holds for all $t\geq N_1$ for some
$N_1\geq N$, and Lemma~\ref{lem:scc} confines a suffix
$t\geq N_2\geq N_1$ to some
$C'\in\SCCp\bigl(\mathcal G\upharpoonright_{(C,\beta\land\neg\alpha_i)}\bigr)$,
contradicting the induction hypothesis on
$(C',\beta\land\neg\alpha_i)\vdash_k\bot$.

Now let $\rho\in\Runs(M)$ satisfy $\mathcal F$, and let
$\widehat\rho=\widehat s_0\,u_0\,\widehat s_1\cdots\in\Runs(\widehat M)$
be its unique lift (Lemma~\ref{lem:app-lifting}) with induced word
$\widehat{w_\rho}$ over $AP\cup Y$. Condition (L2) yields
$\widehat{w_\rho}\models\chi_{\mathcal F}$, so
$\widehat\rho\models\mathbf G\,c\land\psi_{\mathcal F}$ and
$\widehat\rho\in\Runs(\widehat M_c)$; let $e_0e_1\cdots$ be its path from
Lemma~\ref{lem:app-coverage}. Condition \textup{(Safe)} gives
$\widehat\rho\models\mathbf G\,a$. If $\widehat\rho\not\models\psi$, then
$\widehat\rho$ falsifies some clause $\psi_k$, so
by~\eqref{eq:liveness-terms}, $\eta_k(\widehat s_t,u_t)$ holds for all
$t\geq N_0$, placing $e_t$ in $\mathcal G_k$, and Lemma~\ref{lem:scc}
confines a suffix $t\geq N\geq N_0$ to some $C\in\SCCp(\mathcal G_k)$
reachable from $V_0$ in $\mathcal G$ along which each $f_{kl}$ recurs
infinitely often, contradicting $(C,\eta_k)\vdash_k\bot$, or
Proposition~\ref{prop:app-streett} under factored refutation. Hence
$\widehat\rho\models\chi$, and \textup{(L1)} gives $w_\rho\models\Phi$, so
$\rho\models\Phi$.

For a valid refutation certificate, condition (Lasso) is the special case
of (Trap) with $Q(\widehat X)\equiv(\widehat X=\widehat s_m)$ for a
witness state $\widehat s_m$. Under (Trap), the first conjunct yields an
execution prefix $\widehat s_0\,u_0\cdots\widehat s_m$ of $\widehat M_c$
from $\widehat I(\widehat s_0)$ with $Q(\widehat s_m)$, and iterating the
second conjunct produces contiguous $n$-step segments of $\widehat M_c$
visiting $Q$ at every boundary $m+dn$ ($d\geq0$), satisfying $\eta_k$ at
every step $t\geq m$ and each $f_{kl}$ at least once per segment. The
resulting infinite execution $\widehat\rho\in\Runs(\widehat M_c)$
satisfies $\mathbf G\,c$ and $\neg\psi_k$ in~\eqref{eq:liveness-terms} (or, for
a safety refutation reaching $\neg a$ along $\pi_{\mathrm{pre}}$ and continued
under $\chi_{\mathcal F}$, satisfies $\chi_{\mathcal F}\land\neg\mathbf G\,a$),
hence $\chi_{\mathcal F}\land\neg\chi$. By Lemma~\ref{lem:app-lifting} and
two-sided equivalence in (L1) and (L2), its projection onto $X\cup U$
lies in $\Runs(M)$ and satisfies $\mathcal F\land\neg\Phi$, witnessing
$M\not\models_{\mathcal F}\Phi$.

For completeness, take $(Y,\chi,\chi_{\mathcal F})$ with $a=c=\top$ from
Theorem~\ref{thm:logical-completeness}, so $\widehat M_c=\widehat M$.
Since $X$, $U$, and $Y$ have finite width, $\widehat{\mathcal S}$ and
$\mathcal U$ are finite.

Suppose $M\models_{\mathcal F}\Phi$. Let $V\subseteq\widehat{\mathcal S}$
be the states reachable from $\widehat I$ in $\widehat M$, $V_0$ the
states in $V$ satisfying $\widehat I$,
$P_{\widehat s}(\widehat X)\equiv(\widehat X=\widehat s)$, and include
one edge $e_{\widehat s,\widehat s'}:\widehat s\to\widehat s'$ with
$g_{e_{\widehat s,\widehat s'}}(\widehat X,U)\equiv\top$ whenever
$\widehat s\in V$ and $\widehat T(\widehat s,u,\widehat s')$ holds for
some $u\in\mathcal U$. Conditions (Init), (Cons), and (Safe) hold by
construction. Suppose some nontrivial SCC $C$ of $\mathcal G_k$ reachable
from $V_0$ fails (Evt). Then for each $l\in\{1,\ldots,L_k\}$, some
internal edge $\widehat s_l\to\widehat s'_l$ of $C$ in $\mathcal G_k$ and
input $u_l\in\mathcal U$ satisfy
$\widehat T(\widehat s_l,u_l,\widehat s'_l)\land
\eta_k(\widehat s_l,u_l)\land f_{kl}(\widehat s_l,u_l)$. Connecting each
$\widehat s'_l$ to $\widehat s_{(l\bmod L_k)+1}$ along a directed path of
$\eta_k$-compatible steps in $C$ forms a closed walk in $\widehat M$;
following a reachable prefix from $V_0$ to $\widehat s_1$ and repeating
this closed walk yields an execution $\widehat\rho\in\Runs(\widehat M)$
satisfying $\neg\psi_k$, hence $\chi_{\mathcal F}\land\neg\chi$. By
Lemma~\ref{lem:app-lifting}, (L1), and (L2), its projection onto $X\cup U$
satisfies $\mathcal F\land\neg\Phi$, contradicting
$M\models_{\mathcal F}\Phi$. Since $L_k\geq1$ by convention, every
nontrivial SCC of each $\mathcal G_k$ reachable from $V_0$ in $\mathcal G$
satisfies \textup{(Evt)}, yielding a valid proof certificate with
$\mathcal R=\varnothing$.

Conversely, suppose $M\not\models_{\mathcal F}\Phi$. Lifting a violating
execution $\rho\in\Runs(M)$ to
$\widehat\rho=\widehat s_0\,u_0\,\widehat s_1\cdots\in\Runs(\widehat M)$
yields, via (L1) and (L2), an execution satisfying
$\psi_{\mathcal F}\land\neg\psi$ and thus $\neg\psi_k$
in~\eqref{eq:liveness-terms} for some $k$, with $\eta_k(\widehat s_t,u_t)$
holding for all $t\geq N_0$ and each $f_{kl}$ recurring infinitely often.
Because $\widehat{\mathcal S}$ is finite, some state
$\widehat s^*\in\widehat{\mathcal S}$ occurs infinitely often at indices
$t\geq N_0$; choosing $m\geq N_0$ with $\widehat s_m=\widehat s^*$ and a
strictly later $m+n>m$ with $\widehat s_{m+n}=\widehat s^*$ after at
least one occurrence of each $f_{kl}$ yields
$\Pi_{\mathrm{pre}}(\widehat s_0,\widehat s^*)\land
\Pi_{\mathrm{cyc}}(\widehat s^*,\widehat s^*)$ along $e^m$ and $e^n$ in
the single-node self-loop graph ($P_v\equiv\top$, $g_e\equiv\top$).
\end{proof}

\subsection{Factored Fairness Assumptions and Lazy SCC Refutation}
\label{app:streett}

Section~\ref{sec:design-layer} characterizes liveness obligations
semantically via the CNF expansion $\bigwedge_{k=1}^{K}\psi_k$ of
$\psi_{\mathcal F}\rightarrow\psi$. When $\psi_{\mathcal F}$ conjoins $m$
binary fairness premises, such as compassion assumptions
$\mathbf{GF}\,p_j\rightarrow\mathbf{GF}\,q_j\equiv
\mathbf{FG}\,\neg p_j\lor\mathbf{GF}\,q_j$ corresponding to Streett
pairs~\cite{streett1982propositional}, distributing
$\psi_{\mathcal F}\rightarrow\psi$ eagerly into CNF can produce up to $2^m$
clauses per target clause whose negations have the
form~\eqref{eq:liveness-terms}. Lifting the factored SCC simplification and
splitting strategy of generic Emerson--Lei emptiness
checking~\cite{baier2019emptiness} from explicit colored automata to
symbolic predicate graphs with ranking functions, \tool\ places $\psi$ and
$\psi_{\mathcal F}$ in CNF separately after factoring shared subformulas.

Each target CNF clause $\psi^{\mathrm{tgt}}_j$ negates to a conjunction of
$\mathbf{FG}$ and $\mathbf{GF}$ literals. In $\psi_{\mathcal F}$, unit CNF
clauses merge directly with $\neg\psi^{\mathrm{tgt}}_j$ into an initial
persistence predicate $\eta_0$ and recurrence set $F_0$, whereas
multi-literal or empty assumption clauses remain factored; binary clauses sharing a
common literal $\ell$ are further grouped via
$(\ell\lor\ell_1)\land(\ell\lor\ell_2)\equiv\ell\lor(\ell_1\land\ell_2)$.
This yields a finite family $\mathcal A_0$ of \emph{factored fairness
constraints}
\begin{equation}
  A_q \;=\; \bigvee_{b\in B_q}\Bigl(\mathbf{FG}\,\eta_b \ \land\
    \textstyle\bigwedge_{g\in G_b}\mathbf{GF}\,g\Bigr),
  \label{eq:app-streett}
\end{equation}
where omitted $\eta_b$ defaults to $\top$. An execution $\widehat\rho$ of
$\widehat M_c$ satisfies $\psi_{\mathcal F}\land\neg\psi^{\mathrm{tgt}}_j$
iff $\widehat\rho$ satisfies
$\mathbf{FG}\,\eta_0\land\bigwedge_{f\in F_0}\mathbf{GF}\,f\land
\bigwedge_{A_q\in\mathcal A_0}A_q$.

For each $C\in\SCCp\bigl(\mathcal G\upharpoonright_{(V,\eta_0)}\bigr)$
reachable from $V_0$ in $\mathcal G$, recursive
refutation derives $(C,\eta_0,F_0,\mathcal A_0)\vdash\bot$, where
$(C,\beta,F,\mathcal A)\vdash\bot$ rules out any infinite graph suffix in $C$
satisfying $\beta$ continuously, each $f\in F$ infinitely often, and each
$A_q\in\mathcal A$:
\begin{enumerate}
\item \emph{Direct refutation.} $(C,\beta,F,\mathcal A)\vdash\bot$ holds if
  some $f\in F$ satisfies \textup{(Evt)} or \textup{(Rank)} across
  $E_{C,\beta}$.
\item \emph{Local branch pruning and unit propagation.} For
  $A_q\in\mathcal A$, a branch $b=(\eta_b,G_b)\in B_q$ is \emph{locally
  eliminated} on $(C,\beta,F)$ if
  $\SCCp\bigl(\mathcal G\upharpoonright_{(C,\beta\land\eta_b)}\bigr)=\varnothing$,
  or if some $g\in G_b$, or when $\eta_b\not\equiv\top$ some
  $f\in F\cup G_b$, satisfies \textup{(Evt)} or \textup{(Rank)} across
  $E_{C,\beta}$ under step constraint $\beta\land\eta_b$. Let
  $B_q^+\subseteq B_q$ be the surviving branches of each
  $A_q\in\mathcal A$: if $B_q^+=\varnothing$ for any $q$,
  $(C,\beta,F,\mathcal A)\vdash\bot$ holds immediately. Otherwise, let
  $J=\{q\mid |B_q^+|=1\}$ collect all singleton survivors
  $B_q^+=\{(\eta_q^*,G_q^*)\}$ and let
  $\mathcal A'=\{A_q[B_q^+]\mid q\notin J\}$ retain the pruned multi-branch
  constraints; when $J=\varnothing$, steps~3--4 proceed with $\mathcal A'$ in
  place of $\mathcal A$. When $J\neq\varnothing$, set
  $F'=F\cup\bigcup_{q\in J}G_q^*$ and
  $\beta'=\beta\land\bigwedge_{q\in J}\eta_q^*$, and derive
  $(C',\beta',F',\mathcal A')\vdash\bot$ for every
  $C'\in\SCCp\bigl(\mathcal G\upharpoonright_{(C,\beta')}\bigr)$ if any
  $\eta_q^*\not\equiv\top$, or continue on $(C,\beta,F',\mathcal A')$
  otherwise.
\item \emph{Rank slicing.} Rules \textup{(Stab)} and \textup{(Act)}
  strengthen $\beta$ to $\gamma=\beta_=$ or $\gamma=\beta\land\neg\alpha_i$
  as in Sect.~\ref{sec:ranking}, using a rank or activation not yet used on
  the current branch, and derive $(C',\gamma,F,\mathcal A)\vdash\bot$ for
  every $C'\in\SCCp\bigl(\mathcal G\upharpoonright_{(C,\gamma)}\bigr)$,
  where the strengthened step constraint enables further branch pruning in
  step~2.
\item \emph{Lazy branch splitting.} If steps~1--3 do not discharge
  $(C,\beta,F,\mathcal A)$ and $\mathcal A\neq\varnothing$, choose
  $A_q\in\mathcal A$ minimizing $|B_q|$, preferring constraints with some
  $\eta_b\not\equiv\top$; $(C,\beta,F,\mathcal A)\vdash\bot$ holds if, for
  every $b=(\eta_b,G_b)\in B_q$ and every
  $C'\in\SCCp\bigl(\mathcal G\upharpoonright_{(C,\beta\land\eta_b)}\bigr)$,
  $(C',\beta\land\eta_b,F\cup G_b,\mathcal A\setminus\{A_q\})\vdash\bot$.
\end{enumerate}

\begin{proposition}[Soundness of factored fairness refutation]
\label{prop:app-streett}
If $(C,\eta_0,F_0,\mathcal A_0)\vdash\bot$ is derived for every
$C\in\SCCp\bigl(\mathcal G\upharpoonright_{(V,\eta_0)}\bigr)$ reachable
from $V_0$ in $\mathcal G$ and each target clause $\psi^{\mathrm{tgt}}_j$,
then every covered execution of $\widehat M_c$ satisfies
$\psi_{\mathcal F}\rightarrow\psi$.
\end{proposition}

\begin{proof}
Suppose a symbolic graph execution has a suffix
$(e_t,\widehat s_t,u_t)_{t\geq N}$ in $C$ satisfying $\widehat T_{e_t,\beta}$
for all $t\geq N$, each $f\in F$ infinitely often, and each
$A_q\in\mathcal A$. Step~1 and the rank-slicing cases of step~3 follow by
the same local edge-exclusion and finite-domain well-foundedness arguments as
in the proof of Theorem~\ref{thm:soundness}. In step~2, if the
execution satisfied an eliminated branch $b=(\eta_b,G_b)$, then from some
$N_1\geq N$ onward $\eta_b(\widehat s_t,u_t)$ would hold at every step,
confining a suffix to a nontrivial SCC of
$\mathcal G\upharpoonright_{(C,\beta\land\eta_b)}$ by Lemma~\ref{lem:scc}
along which every event in $F\cup G_b$ recurred infinitely often,
contradicting acyclicity, \textup{(Evt)}, or well-foundedness of
$\prec_{\mathrm{lex}}$ under $\beta\land\eta_b$ on
$\mathcal G\upharpoonright_{(C,\beta)}$. Hence the execution satisfies a
surviving branch in $B_q^+$ for every $A_q\in\mathcal A$: no $B_q^+$ can be
empty, and for all $q\in J$ a single cutoff $N_1\geq N$ exists after which
every $\eta_q^*$ holds continuously while every event in $F'$ recurs
infinitely often, confining a suffix to a nontrivial SCC $C'$ of
$\mathcal G\upharpoonright_{(C,\beta')}$ that satisfies
$(C',\beta',F',\mathcal A')$. In step~4, the execution satisfies at least
one $b\in B_q$ of the split constraint $A_q$, confining a suffix to a
nontrivial SCC $C'$ of $\mathcal G\upharpoonright_{(C,\beta\land\eta_b)}$
satisfying $(C',\beta\land\eta_b,F\cup G_b,\mathcal A\setminus\{A_q\})$,
contradicting the induction hypothesis. Finally, any covered execution of
$\widehat M_c$ violating $\psi_{\mathcal F}\rightarrow\psi$ falsifies some
$\psi^{\mathrm{tgt}}_j$, traverses a finite prefix in $\mathcal G$ from
$V_0$, and from some cutoff onward satisfies $\eta_0$ continuously while
satisfying $F_0$ and $\mathcal A_0$, confining its suffix to a nontrivial
SCC $C$ of $\mathcal G\upharpoonright_{(V,\eta_0)}$ reachable from $V_0$ in
$\mathcal G$ and contradicting the refutation of
$(C,\eta_0,F_0,\mathcal A_0)$.
\end{proof}

\subsection{Deterministic Ghost State and Selective State Lemmas}
\label{app:ghost-lemmas}

Section~\ref{sec:implementation} extends Stage-2 certificates over
$\widehat M_c=(\widehat X,U,\widehat I,\widehat T_c)$ with deterministic RTL
ghost registers and selectively imported state lemmas. Under the
settled-boundary lowering of Sect.~\ref{sec:implementation} and
Appendix~\ref{app:initialization}, each state $\widehat s\in\widehat{\mathcal S}$
records the settled circuit and observation valuation at a step boundary
(including RTL storage, settled input levels, clock coordinates, passive
sampled-value registers, and Stage-1 histories $Y$) so that the post-boundary of
step~$t$ is the pre-boundary of step~$t+1$, while $u\in\mathcal U$ carries
intracycle transition choices. We formalize both extensions over this base
$\widehat M_c$ and establish their soundness.

\paragraph{Deterministic RTL ghost extensions.}
Unlike Stage-1 history variables $Y$ (Definition~\ref{def:history}), which
update solely over $AP\cup Y$ for design-independent word checking, a Stage-2
certificate may declare an ordered tuple of typed ghost variables
$Z=(z_1,\ldots,z_g)$ over finite domains $\mathcal D_1,\ldots,\mathcal D_g$
(packed integrals and bounded fixed-size integral arrays, writing
$\mathcal Z=\prod_{j=1}^{g}\mathcal D_j$) after $(Y,\chi,\chi_{\mathcal F})$ is
frozen. Given the target sampling predicate $\kappa(\widehat X,U,\widehat X')$
of Sect.~\ref{sec:implementation} (with $\kappa\equiv\top$ when unclocked),
each $z_j$ specifies a total \emph{triangular initializer}
$\iota^{\mathrm{gh}}_j:\widehat{\mathcal S}\times\prod_{i<j}\mathcal D_i\to
\mathcal D_j$ in declaration order and a total \emph{pre-boundary update}
$\upsilon^{\mathrm{gh}}_j:\widehat{\mathcal S}\times\mathcal Z\to\mathcal D_j$
with stepping mode $\sigma_j\in\{\mathsf{global},\mathsf{sample}\}$, defining
\begin{equation}
  \widetilde\upsilon^{\mathrm{gh}}_j(\widehat s,z,u,\widehat s')=
  \begin{cases}
    \upsilon^{\mathrm{gh}}_j(\widehat s,z) &
      \text{if }\sigma_j=\mathsf{global}
      \text{ or }\bigl(\sigma_j=\mathsf{sample}\land
        \kappa(\widehat s,u,\widehat s')\bigr),\\
    z_j &
      \text{if }\sigma_j=\mathsf{sample}\land
        \neg\kappa(\widehat s,u,\widehat s').
  \end{cases}
  \label{eq:app-ghost-step}
\end{equation}
Both $\iota^{\mathrm{gh}}_j$ and $\upsilon^{\mathrm{gh}}_j$ are pure total
functions (excluding \texttt{\$past} over $Z$ and intracycle race witnesses,
with four-state operations total under four-state value equality `$=$'). Over
$\widehat X_Z=\widehat X\cup Z$ with state space
$\widehat{\mathcal S}_Z=\widehat{\mathcal S}\times\mathcal Z$, the
\emph{ghost-extended system}
$\widehat M_{c,Z}=(\widehat X_Z,U,\widehat I_Z,\widehat T_{c,Z})$ has
\begin{align}
  \widehat I_Z(\widehat s,z)\ &\equiv\
    \widehat I(\widehat s)\land
    \bigwedge_{j=1}^{g}
      \bigl(z_j=\iota^{\mathrm{gh}}_j(\widehat s,z_1,\ldots,z_{j-1})\bigr),
    \label{eq:app-ghost-init}\\
  \widehat T_{c,Z}\bigl((\widehat s,z),u,(\widehat s',z')\bigr)\ &\equiv\
    \widehat T_c(\widehat s,u,\widehat s')\land
    \bigwedge_{j=1}^{g}
      \bigl(z'_j=\widetilde\upsilon^{\mathrm{gh}}_j(\widehat s,z,u,\widehat s')\bigr).
    \label{eq:app-ghost-trans}
\end{align}

\begin{lemma}[Bijective ghost extension]
\label{lem:app-ghost-lifting}
Projection $\pi_{\widehat X\cup U}$ onto $\widehat X\cup U$ maps
$\Runs(\widehat M_{c,Z})$ bijectively onto $\Runs(\widehat M_c)$ and preserves
every predicate over $\widehat X\cup U$. Hence
$\widehat M_{c,Z}\models_{\psi_{\mathcal F}}\chi$ iff
$\widehat M_c\models_{\psi_{\mathcal F}}\chi$.
\end{lemma}

\begin{proof}
For any $\widehat\rho=\widehat s_0\,u_0\,\widehat s_1\cdots\in\Runs(\widehat M_c)$,
triangularity of $(\iota^{\mathrm{gh}}_1,\ldots,\iota^{\mathrm{gh}}_g)$ fixes
$z_{0,j}=\iota^{\mathrm{gh}}_j(\widehat s_0,z_{0,1},\ldots,z_{0,j-1})$
sequentially for $j=1,\ldots,g$ satisfying $\widehat I_Z(\widehat s_0,z_0)$,
and totality of $\widetilde\upsilon^{\mathrm{gh}}$ fixes
$z_{t+1,j}=\widetilde\upsilon^{\mathrm{gh}}_j(\widehat s_t,z_t,u_t,\widehat s_{t+1})$
for all $t\geq0$ satisfying $\widehat T_{c,Z}$. Conversely,
\eqref{eq:app-ghost-init}--\eqref{eq:app-ghost-trans} project to $\widehat I$
and $\widehat T_c$, so $\pi_{\widehat X\cup U}$ is bijective and preserves
$\psi_{\mathcal F}$ and $\chi$ over $AP\cup Y$.
\end{proof}

By Lemma~\ref{lem:app-ghost-lifting}, ghost variables may appear in Stage-2
node predicates, edge guards, state lemmas, bit-vector ranks, and
\textup{(Lasso)} or \textup{(Trap)} refutation witnesses over $\widehat M_{c,Z}$.

\paragraph{Selective state lemmas.}
Let $\widetilde M_c=(\widetilde X,U,\widetilde I,\widetilde T_c)$ denote
$\widehat M_{c,Z}$ (with $Z=\varnothing$ when no ghosts are declared, and any
source-contract state invariant entailed by $c$ enforced on $\widetilde I$ and
at both endpoints of $\widetilde T_c$, which preserves $\Runs(\widetilde M_c)$).
In proof mode (refutation witnesses do not admit state lemmas), a certificate
may declare an ordered sequence of Boolean boundary predicates
$\mathcal L=(L_1(\widetilde X),\ldots,L_q(\widetilde X))$ with strictly earlier
dependencies $D_m\subseteq\{1,\ldots,m-1\}$ and rules
$\rho_m\in\{\mathsf{inductive},\mathsf{implication}\}$, checked globally before
graph verification via \textup{(Lem-Init)}--\textup{(Lem-Step)} when
$\rho_m=\mathsf{inductive}$ and \textup{(Lem-Imp)} when
$\rho_m=\mathsf{implication}$:
\begin{align}
  \text{(Lem-Init)}\quad
    &\widetilde I(\widetilde X)\land
     \textstyle\bigwedge_{d\in D_m}L_d(\widetilde X)
     \;\Rightarrow\; L_m(\widetilde X),
    \label{eq:app-lem-init}\\
  \text{(Lem-Step)}\quad
    &\widetilde T_c(\widetilde X,U,\widetilde X')\land L_m(\widetilde X)\land
     \textstyle\bigwedge_{d\in D_m}
       \bigl(L_d(\widetilde X)\land L_d(\widetilde X')\bigr)
     \;\Rightarrow\; L_m(\widetilde X'),
    \label{eq:app-lem-step}\\
  \text{(Lem-Imp)}\quad
    &\textstyle\bigwedge_{d\in D_m}L_d(\widetilde X)
     \;\Rightarrow\; L_m(\widetilde X).
    \label{eq:app-lem-imp}
\end{align}

A proof certificate specifies a default import set
$U_{\mathrm{def}}\subseteq\{1,\ldots,q\}$ and optional overrides
$U(v),U(e),U(r_i)\subseteq\{1,\ldots,q\}$ (defaulting to $U_{\mathrm{def}}$).
Let $K\subseteq E$ retain edges with nonempty transition selections not pruned
as unsatisfiable by optional control-slice prechecks (so $\widetilde T_e$ is
unsatisfiable for every $e\in E\setminus K$), and write
$L_U(\widetilde X)\equiv\bigwedge_{m\in U}L_m(\widetilde X)$ and
$L_U^{\leftrightarrow}(\widetilde X,\widetilde X')\equiv
L_U(\widetilde X)\land L_U(\widetilde X')$. Selective checking assumes only the
scoped lemma subset in each local SMT obligation:
\begin{enumerate}
\item \emph{Initial coverage:} $\widetilde I(\widetilde X)$ is satisfiable and
  $\widetilde I(\widetilde X)\land L_{U_0}(\widetilde X)\Rightarrow
  \bigvee_{v\in V_0}P_v(\widetilde X)$, where $U_0=\bigcup_{v\in V_0}U(v)$.
\item \emph{Successor coverage:} for each $v\in V$ and concrete transition
  branch $t$ of $\widetilde T_c$,
  $P_v(\widetilde X)\land\widetilde T_{c,t}(\widetilde X,U,\widetilde X')\land
  L_{U(v)}^{\leftrightarrow}(\widetilde X,\widetilde X')\Rightarrow
  \bigvee_{e\in E_t(v)}\bigl(g_e(\widetilde X,U)\land
  P_{\mathrm{dst}(e)}(\widetilde X')\bigr)$ over outgoing edges $E_t(v)$
  selecting~$t$.
\item \emph{Edge safety and suffix filtering:} for $e\in K$, \textup{(Safe)}
  checks $\widetilde T_e\land L_{U(e)}^{\leftrightarrow}\Rightarrow a$, and the
  selectively restricted subgraph
  $\mathcal G^{\mathrm{sel}}\upharpoonright_{(D,\beta)}$ retains $e$ unless
  $\widetilde T_{e,\beta}\land L_{U(e)}^{\leftrightarrow}$ is unsatisfiable.
\item \emph{Event and rank obligations:} on a region $C\subseteq V$, direct and
  branch event exclusion \textup{(Evt)} assume $L_{U_K(C)}^{\leftrightarrow}$
  with $U_K(C)=\bigcup_{v\in C}U(v)\cup
  \bigcup_{e\in K:\,\mathrm{src}(e),\mathrm{dst}(e)\in C}U(e)$, while
  \textup{(Rank)}, \textup{(Stab)}, \textup{(Act)}, and branch-order probes in
  Proposition~\ref{prop:app-streett} for $r_i\in\mathcal R$ assume
  $L_{U(r_i)}^{\leftrightarrow}$.
\end{enumerate}

\begin{proposition}[Soundness of ghost state and selective lemma import]
\label{prop:app-selective-lemmas}
Let $(Y,\chi,\chi_{\mathcal F})$ be a valid reactivity reduction of
$(\Phi,\mathcal F)$, $Z$ a deterministic ghost extension of $\widehat M_c$, and
$\mathcal L=(L_1,\ldots,L_q)$ a lemma sequence on $\widetilde M_c=\widehat M_{c,Z}$
satisfying \textup{(Lem-Init)}--\textup{(Lem-Imp)}. Write $\mathcal G_K$ for
$\mathcal G$ restricted to $K\subseteq E$. If $\mathcal G$ and $\mathcal R$ over
$\widetilde M_c$ satisfy selectively imported coverage, \textup{(Safe)}, and SCC
refutation for every
$C\in\SCCp\bigl(\mathcal G^{\mathrm{sel}}\upharpoonright_{(V,\eta_k)}\bigr)$
reachable from $V_0$ in $\mathcal G_K$ (or factored refutation as in
Proposition~\ref{prop:app-streett}), then $M\models_{\mathcal F}\Phi$.
\end{proposition}

\begin{proof}
Write $L_{\mathrm{all}}(\widetilde s)\equiv\bigwedge_{m=1}^{q}L_m(\widetilde s)$,
and construct the globally strengthened abstraction graph
$\mathcal G^{\mathcal L}=(V,V_0,K,P^{\mathcal L},g)$ over $\widetilde M_c$ by
setting $P_v^{\mathcal L}(\widetilde s)\equiv P_v(\widetilde s)\land
L_{\mathrm{all}}(\widetilde s)$ while keeping guards, transition selections, and
ranks $\mathcal R$ unchanged.

If $\widetilde I(\widetilde s_0)$ holds, strong induction on $m=1,\ldots,q$
using $D_m\subseteq\{1,\ldots,m-1\}$ with \textup{(Lem-Init)} or
\textup{(Lem-Imp)} gives $L_m(\widetilde s_0)$ for all $m$, hence
$L_{\mathrm{all}}(\widetilde s_0)$ and $L_{U_0}(\widetilde s_0)$; selective
initial coverage then yields $P_v^{\mathcal L}(\widetilde s_0)$ for some
$v\in V_0$, proving \textup{(Init)} for $\mathcal G^{\mathcal L}$. Likewise, if
$P_v^{\mathcal L}(\widetilde s)\land\widetilde T_{c,t}(\widetilde s,u,\widetilde s')$
holds, then $P_v(\widetilde s)$ and $L_{\mathrm{all}}(\widetilde s)$ hold, and
strong induction on $m=1,\ldots,q$ gives $L_m(\widetilde s')$: for each
$d\in D_m$, $d<m$ supplies both $L_d(\widetilde s)$ and $L_d(\widetilde s')$,
so \textup{(Lem-Step)} or \textup{(Lem-Imp)} yields $L_m(\widetilde s')$. Thus
$L_{\mathrm{all}}(\widetilde s')$ and
$L_{U(v)}^{\leftrightarrow}(\widetilde s,\widetilde s')$ hold, and selective
successor coverage gives an outgoing $e\in E_t(v)$ with
$g_e(\widetilde s,u)\land P_{\mathrm{dst}(e)}(\widetilde s')$; since
$\widetilde T_e$ is satisfiable, $e\in K$, proving \textup{(Cons)} for
$\mathcal G^{\mathcal L}$.

On $\mathcal G^{\mathcal L}$, every $e\in K$ satisfies
$\widetilde T_e^{\mathcal L}\equiv\widetilde T_e\land L_{\mathrm{all}}(\widetilde X)\land
L_{\mathrm{all}}(\widetilde X')$, which entails
$\widetilde T_e\land L_U^{\leftrightarrow}$ for any $U\subseteq\{1,\ldots,q\}$,
so selective \textup{(Safe)} implies \textup{(Safe)} on $\mathcal G^{\mathcal L}$.
For any $D^{\mathcal L}\subseteq D\subseteq V$ and step constraint $\gamma$,
every edge $e\in E_{D^{\mathcal L},\gamma}^{\mathcal L}$ of
$\mathcal G^{\mathcal L}\upharpoonright_{(D^{\mathcal L},\gamma)}$ lies in $K$,
has endpoints in $D$, and admits a transition satisfying
$\widetilde T_{e,\gamma}\land L_{U(e)}^{\leftrightarrow}$, yielding
\begin{equation}
  E_{D^{\mathcal L},\gamma}^{\mathcal L}\ \subseteq\
  E_{D,\gamma}^{\mathrm{sel}}.
  \label{eq:app-selective-edge-inc}
\end{equation}
Thus every nontrivial SCC $C^{\mathcal L}$ of
$\mathcal G^{\mathcal L}\upharpoonright_{(D^{\mathcal L},\gamma)}$ lies in a
unique nontrivial SCC $C$ of
$\mathcal G^{\mathrm{sel}}\upharpoonright_{(D,\gamma)}$, and for
$D^{\mathcal L}=D=V$, $\gamma=\eta_k$, reachability of $C^{\mathcal L}$ from
$V_0$ in $\mathcal G^{\mathcal L}$ implies reachability of $C$ from $V_0$ in
$\mathcal G_K$. Induction on the selective refutation derivation on $(C,\beta)$
(or $(C,\beta,F,\mathcal A)$) then rules out any infinite suffix of
$\mathcal G^{\mathcal L}$ in $D^{\mathcal L}\subseteq C$ satisfying $\beta$ and
the required recurrences: edge implications proved under
$L_{U_K(C)}^{\leftrightarrow}$ or $L_{U(r_i)}^{\leftrightarrow}$ across
$E_{C,\beta}^{\mathrm{sel}}$ transfer to
$E_{D^{\mathcal L},\beta}^{\mathcal L}$, and recursive suffix steps under
\textup{(Stab)}, \textup{(Act)}, or $\mathbf{FG}$ branches confine any surviving
suffix to a nontrivial SCC of
$\mathcal G^{\mathcal L}\upharpoonright_{(D^{\mathcal L},\gamma)}$, which lies
in a selective child of $\mathcal G^{\mathrm{sel}}\upharpoonright_{(C,\gamma)}$
by~\eqref{eq:app-selective-edge-inc}. Theorem~\ref{thm:soundness}(i) (and
Proposition~\ref{prop:app-streett}) on $\mathcal G^{\mathcal L}$ give
$\widehat M_{c,Z}\models_{\psi_{\mathcal F}}\chi$;
Lemma~\ref{lem:app-ghost-lifting}, \textup{(L1)}--\textup{(L2)}, and
Lemma~\ref{lem:app-lifting} yield $M\models_{\mathcal F}\Phi$.
\end{proof}

\section{Initialization Semantics}
\label{app:execution}
\label{app:initialization}

\tool\ constructs the initial-state predicate $I(X)$ of $M=(X,U,I,T)$ in three
stages: declaration-level storage initialization, symbolic execution of an
optional startup or reset protocol, and projection onto the verification state
space.

\paragraph{Source initialization.}
Let $D$ denote the tuple of RTL storage variables prior to zero-time
initialization, and let $\mu$ select the policy for storage variables that
lack an explicit source initializer: under language defaults~\cite{ieee1800sv},
unspecified four-state variables start at all-$\mathsf X$ and two-state
variables at zero, whereas under the symbolic policy unspecified storage
starts at arbitrary known bit-vector values, while explicit source
initializers are honored under either policy. Write $D_\mu(D)$ for the
resulting predicate on $D$. Let $W_j$ denote the settled circuit valuation
at protocol boundary~$j$, comprising storage values, external input levels,
and frontend sampled-value registers, and let $T_{\mathrm{init}}(D,W_0)$
relate pre-initialization storage $D$ to the initial settled boundary $W_0$
after executing supported race-free zero-time initializers, settling
combinational logic, and enforcing any source initialization assumptions.
The admissible valuations at boundary~$0$ are given by
\begin{equation}
  I_{\mathrm{src}}^\mu(W_0)=
    \exists D.\ D_\mu(D)\land T_{\mathrm{init}}(D,W_0).
  \label{eq:source-initialization}
\end{equation}

\paragraph{Startup execution.}
A startup protocol $\zeta$ of length $L\geq0$ specifies input constraints
$A_0,\ldots,A_L$ at successive settled boundaries together with optional
hold constraints $H_1,\ldots,H_L$ specifying which inputs remain equal
across adjacent boundaries, with omitted $H_j$ defaulting to $\top$. Let
$T_{\mathrm{start}}(W_{j-1},W_j)$ denote the RTL update relation
from boundary $j-1$ to~$j$; a legal startup
trace $W_0,\ldots,W_L$ satisfies
\begin{equation}
  \Theta_{\mu,\zeta}(W_0,\ldots,W_L)=
  I_{\mathrm{src}}^\mu(W_0)\land
  \bigwedge_{j=0}^{L}A_j(W_j)\land
  \bigwedge_{j=1}^{L}
    \bigl(T_{\mathrm{start}}(W_{j-1},W_j)\land H_j(W_{j-1},W_j)\bigr).
  \label{eq:startup-execution}
\end{equation}
Each $A_j$ constrains external inputs only, while storage updates follow
from executing $T_{\mathrm{start}}$: an asynchronous-reset protocol pulses
and releases reset with polarity checked against the RTL while holding other
inputs stable, whereas a synchronous-reset protocol includes the required
active clock edges explicitly. When no startup protocol is configured,
$L=0$ and $A_0\equiv\top$.

\paragraph{Verification boundary and initial coverage.}
Let $B(W_L,X)$ map the terminal startup valuation $W_L$ to the verification
state $X$, retaining hardware storage, frontend sampled-value registers, and
initial clock-phase coordinates while imposing any configured post-reset
boundary assumptions. Projecting onto $X$ defines
$I(X)\equiv I_{\mu,\zeta}(X)$ of $M$:
\begin{equation}
  I_{\mu,\zeta}(X)=
    \exists W_0,\ldots,W_L.\
    \Theta_{\mu,\zeta}(W_0,\ldots,W_L)\land B(W_L,X).
  \label{eq:initial-projection}
\end{equation}
On the extended system $\widehat M$ over $\widehat X=X\cup Y$, checking
initial coverage \textup{(Init)} reduces directly to checking
unsatisfiability of
\begin{equation}
  \Theta_{\mu,\zeta}(W_0,\ldots,W_L)\land B(W_L,X)\land
  \textstyle\bigwedge_{y\in Y}\bigl(y=\iota(y)\bigr)\land
  \neg\textstyle\bigvee_{v\in V_0}P_v(\widehat X),
  \label{eq:initial-coverage-query}
\end{equation}
without eliminating the existential quantifiers in~\eqref{eq:source-initialization}
or~\eqref{eq:initial-projection}: a satisfying assignment exhibits a legal
startup trace ending in an initial state uncovered by $V_0$, whereas
unsatisfiability proves \textup{(Init)}. \tool\ also checks satisfiability
of $I_{\mu,\zeta}(X)$ independently to guard against vacuous startup
configurations.

\section{Extended Baseline Results and Per-Repository Breakdown}
\label{app:benchmarks}

In addition to the four main-text baselines (Sect.~\ref{sec:evaluation}), we
evaluated \texttt{nuXmv-word}, which runs word-level IC3 $k$-liveness with
implicit predicate abstraction over MathSAT in
nuXmv~$2.2.0$~\cite{cavada2014nuxmv} on Btor2/VMT models lowered by
Yosys~\cite{wolf2013yosys}. Across the $264$ Yosys-supported tasks, its
cone-of-influence state width jumps from a mean of $387$ bits on standalone
modules to $69.7\text{k}$ bits on multi-module designs (up to $148\text{k}$
bits), and it resolves $29$ of $340$ tasks overall ($8.5\%$): $12$ of $219$
\textsc{Counter Kernels} ($5.5\%$), $12$ of $20$ \textsc{Standalone Modules}
($60.0\%$), and $5$ of $101$ \textsc{Multi-Module Designs} ($5.0\%$, or $5$ of
$28$, $17.9\%$, on frontend-supported multi-module designs). Keeping counters as
indivisible bit-vectors forfeits the per-bit monotonicity that allows bit-level
$k$-liveness and \texttt{rlive} to collapse isolated binary counters, forcing
the solver to synthesize Craig-interpolant predicates that proliferate rapidly
across wide datapaths and cross-module handshakes.

Table~\ref{tab:app-repo-breakdown} disaggregates the $340$-task corpus across
upstream hardware repositories, reporting how each repository divides between
single-module tasks $1\text{M}$ in \textsc{Counter Kernels} or
\textsc{Standalone Modules} and multi-module tasks $\text{MM}$ in
\textsc{Multi-Module Designs}, together with elaborated design scale, tasks
solved by \tool\ and all five symbolic baselines, certificate SVA line counts,
and median certificate checking times. \textsc{Other RTL Cores} aggregates
seven open-source repositories contributing one or two tasks each: two
standalone tasks from \textsc{SymbiYosys}, one standalone divider from
\textsc{ZipCPU}, one standalone pipelined AXI-Stream FIFO from
\textsc{verilog-axis}, and four multi-module designs from \textsc{Ibex},
\textsc{HPDcache}, \textsc{BlackParrot}, and \textsc{wb2axip}.

\begin{table}[ht]
\caption{Per-repository scale, solved task counts under an $1800$\,s timeout,
certificate SVA LoC (\texttt{Cert.}), and median checking time (\texttt{Check})
across all $340$ benchmarks. Scale and \texttt{Cert.} columns report
$\text{median}/\text{max}$; \texttt{nX-k}, \texttt{nX-r}, and \texttt{nX-w}
denote \texttt{nuXmv-klive}, \texttt{nuXmv-rlive}, and \texttt{nuXmv-word}.}
\label{tab:app-repo-breakdown}
\centering
\scriptsize
\renewcommand{\arraystretch}{1.18}
\setlength{\tabcolsep}{1.45pt}
\begin{tabular}{lccccccccccccc}
\hline
\rowcolor{hdrbg}Repository & $1\text{M}/\text{MM}$ & Mods & RTL LoC & State bits
 & \tool & \texttt{nX-k} & \texttt{nX-r} & \texttt{nX-w} & \texttt{SBY} & \texttt{EBMC}
 & Cert. & Check \\
\hline
\textsc{NeuralMC}~\cite{giacobbe2024neuralmc} & $219/0$ & $1/1$   & $24/103$            & $21/52$             & \champ{219} & \champ{219} & \champ{219} & 12 & 57 & 141 & $21/43$   & 0.11\,s \\
\textsc{BedRock-RTL}                          & $4/25$  & $15/49$ & $2713/6252$         & $31/563$            &  \champ{29} &   4 &   2 &  3 &  3 &   0 & $28/504$  & 0.80\,s \\
\textsc{OpenTitan}                            & $3/23$  & $11/43$ & $1962/12.3\text{k}$ & $102/6883$          &  \champ{25} &   1 &   2 &  1 &  2 &   0 & $52/276$  & 1.88\,s \\
\textsc{Caliptra ECC}                         & $0/25$  & $2/27$  & $3721/8636$         & $378/62.5\text{k}$  &  \champ{25} &   0 &   1 &  0 &  0 &   0 & $51/78$   & 7.35\,s \\
\textsc{CVA6 / AutoSVA}~\cite{orenes2021autosva} & $7/5$ & $1/13$ & $2466/5349$         & $419/1.28\text{M}$  &  \champ{12} &   9 &   8 & 10 &  9 &   0 & $53/385$  & 1.58\,s \\
\textsc{AVR}~\cite{goel2019rtl}               & $1/9$   & $3/3$   & $147/192$           & $37/37$             &  \champ{10} &   1 &   1 &  0 &  1 &   1 & $47/175$  & 3.48\,s \\
\textsc{PULP}                                 & $0/7$   & $8/20$  & $843/4892$          & $110/2192$          &   \champ{6} &   3 &   1 &  0 &  3 &   0 & $91/309$  & 2.65\,s \\
\textsc{Adams Bridge}                         & $1/3$   & $9/27$  & $6026/6838$         & $6524/13.0\text{k}$ &   \champ{4} &   1 &   1 &  1 &  2 &   0 & $123/125$ & 38.41\,s \\
\textsc{Other RTL Cores}                      & $4/4$   & $2/43$  & $1432/8297$         & $966/105\text{k}$   &   \champ{8} &   3 &   3 &  2 &  3 &   1 & $26/360$  & 0.91\,s \\
\hline
\rowcolor{sumrowbg}\textbf{Total / All (340)} & $\mathbf{239/101}$ & $\mathbf{1/49}$ & $\mathbf{44/12.3}$\textbf{k} & $\mathbf{27/1.28}$\textbf{M} & \champ{338} & 241 & 238 & 29 & 80 & 143 & $\mathbf{23/504}$ & \textbf{0.14\,s} \\
\hline
\end{tabular}
\end{table}

\section{Certificate Artifact for the Motivating Example}
\label{app:fifo-cert}

Listing~\ref{lst:app-fifo-cert} shows the machine-checked Stage-1 reduction
artifact (JSON) and Stage-2 proof certificate (annotated SystemVerilog) for the
four-slot circular FIFO in Fig.~\ref{fig:fifo-example} and
Example~\ref{ex:fifo}. In Stage~1, atomic propositions \texttt{ap0}--\texttt{ap4}
bind to \texttt{|m}, \texttt{v[s] \&\& t==s}, \texttt{\$stable(s)},
\texttt{|v}, and \texttt{out\_rdy}, while \texttt{cancel0\_now} and
\texttt{cancel0\_since} track active-low reset \texttt{!rst\_n} at and between
clock samples; history bits \texttt{y} and \texttt{y\_out} implement
\eqref{eq:fifo-history}, and \texttt{s\_ok} latches \texttt{\$stable(s)}.
In Stage~2, the wrapper module \texttt{FifoProof} adds no hardware: Slang
type-checks its pure state expressions directly in the \texttt{fifo} scope.
Read-only \texttt{vig\_observe} declarations bind Stage-1 histories, sampled
operands (\texttt{sp} for the previous sample of~\texttt{s}), and the four-phase
clock coordinate~\texttt{ph} (where $\texttt{ph}=1\to2$ is \texttt{posedge clk}).
The inductive invariant \texttt{Inv}~\eqref{eq:fifo-inv} is checked once
globally as a \texttt{vig\_lemma} and imported selectively via
\texttt{vig\_using="Inv"} onto the four post-reset \texttt{vig\_node} regions
and \textbf{Behind}'s ranks, leaving \textbf{Uninit} outside its SMT cone; when
\texttt{\$stable(s)} is violated ($\neg\texttt{s\_ok}$ or $\texttt{s}\neq\texttt{sp}$),
transitions route into \textbf{Uninit}, which is excluded by $\mathbf{FG}\,\texttt{s\_ok}$.
Finally, \texttt{DistRank} with \texttt{vig\_activation} \texttt{PopAct} and
residual rank \texttt{FairRank} discharge \textbf{Behind} via \textup{(Act)}
and \textup{(Rank)} as in Example~\ref{ex:fifo}.

\begin{lstlisting}[language=Verilog,basicstyle=\ttfamily\scriptsize,
  caption={Stage-1 reactivity reduction (top) and Stage-2 annotated
  SystemVerilog proof certificate (bottom) for the FIFO in
  Fig.~\ref{fig:fifo-example}, verified by \tool.},
  label={lst:app-fifo-cert},
  morekeywords={module,endmodule,property,endproperty,bit,logic},
  columns=fullflexible,keepspaces=true,showstringspaces=false,
  frame=single,framesep=3pt,xleftmargin=1mm,xrightmargin=1mm]
// Stage-1 reactivity reduction (JSON)
{"histories": [
   {"name": "y", "initial": false,
    "update": "((y & !cancel0_since) | (!cancel0_now & ap0)) & !ap1"},
   {"name": "y_out", "initial": false,
    "update": "((y_out & !cancel0_since) | (!cancel0_now & ap3)) & !ap4"},
   {"name": "s_ok", "initial": true, "update": "s_ok & ap2"}],
 "target":      "G F (!y | cancel0_since | ap1)",
 "assumptions": "(F G s_ok) & (G F (!y_out | cancel0_since | ap4))"}

// Stage-2 graph and activated-ranking certificate (SystemVerilog)
(* vig_scope = "fifo", vig_target = "HeadResp" *)
module FifoProof;
  (* vig_observe = "history",         vig_of = "y" *)             bit y;
  (* vig_observe = "history",         vig_of = "y_out" *)         bit y_out;
  (* vig_observe = "history",         vig_of = "s_ok" *)          bit s_ok;
  (* vig_observe = "cancel_history",  vig_of = "cancel0_since" *) bit c_rst;
  (* vig_observe = "sampled_operand", vig_of = "ap2" *)           logic [1:0] sp;
  (* vig_observe = "clock_phase",     vig_of = "clk" *)           bit [1:0] ph;

  (* vig_lemma *) property Inv;
    !s_ok || ({h, t, v, m} === 12'bx && !y) || (
      !$isunknown({h, t, v, m, sp}) &&
      (ph == 2'd1 || s === sp) && ((v == 4'hF) -> (h == t)) &&
      (v[0] == ((v == 4'hF) || (2'(2'd0 - t) < 2'(h - t)))) &&
      (v[1] == ((v == 4'hF) || (2'(2'd1 - t) < 2'(h - t)))) &&
      (v[2] == ((v == 4'hF) || (2'(2'd2 - t) < 2'(h - t)))) &&
      (v[3] == ((v == 4'hF) || (2'(2'd3 - t) < 2'(h - t)))) &&
      (m == {3'b0, v[sp]}) && (!y || c_rst || v[sp]));
  endproperty

  (* vig_node, vig_initial *) property Uninit;
    !s_ok || ({h, t, v, m} === 12'bx && !y);
  endproperty
  (* vig_node, vig_using = "Inv" *) property Empty;
    s_ok && !$isunknown({h, t, v, m}) && v == 4'h0;
  endproperty
  (* vig_node, vig_using = "Inv" *) property Front;
    s_ok && !$isunknown({h, t, v, m}) && v[sp] && t == sp;
  endproperty
  (* vig_node, vig_using = "Inv" *) property Other;
    s_ok && !$isunknown({h, t, v, m}) && v != 4'h0 && !v[sp];
  endproperty
  (* vig_node, vig_using = "Inv" *) property Behind;
    s_ok && !$isunknown({h, t, v, m}) && v[sp] && t != sp;
  endproperty

  (* vig_edge, vig_from="Uninit", vig_to="Uninit" *) property EUU; 1'b1; endproperty
  (* vig_edge, vig_from="Uninit", vig_to="Empty" *)  property EUE; 1'b1; endproperty
  (* vig_edge, vig_from="Empty",  vig_to="Empty" *)  property EEE; 1'b1; endproperty
  (* vig_edge, vig_from="Empty",  vig_to="Front" *)  property EEF; 1'b1; endproperty
  (* vig_edge, vig_from="Empty",  vig_to="Other" *)  property EEO; 1'b1; endproperty
  (* vig_edge, vig_from="Empty",  vig_to="Uninit" *)
    property EEU; !s_ok || s !== sp; endproperty
  (* vig_edge, vig_from="Front",  vig_to="Front" *)  property EFF; 1'b1; endproperty
  (* vig_edge, vig_from="Front",  vig_to="Empty" *)  property EFE; 1'b1; endproperty
  (* vig_edge, vig_from="Front",  vig_to="Other" *)  property EFO; 1'b1; endproperty
  (* vig_edge, vig_from="Front",  vig_to="Uninit" *)
    property EFU; !s_ok || s !== sp; endproperty
  (* vig_edge, vig_from="Other",  vig_to="Other" *)  property EOO; 1'b1; endproperty
  (* vig_edge, vig_from="Other",  vig_to="Empty" *)  property EOE; 1'b1; endproperty
  (* vig_edge, vig_from="Other",  vig_to="Front" *)  property EOF; 1'b1; endproperty
  (* vig_edge, vig_from="Other",  vig_to="Behind" *) property EOB; 1'b1; endproperty
  (* vig_edge, vig_from="Other",  vig_to="Uninit" *)
    property EOU; !s_ok || s !== sp; endproperty
  (* vig_edge, vig_from="Behind", vig_to="Behind" *)
    property EBB; !(ph == 2'd1 && !rst_n); endproperty
  (* vig_edge, vig_from="Behind", vig_to="Front" *)
    property EBF; ph == 2'd1 && rst_n; endproperty
  (* vig_edge, vig_from="Behind", vig_to="Empty" *)
    property EBE; ph == 2'd1 && !rst_n; endproperty
  (* vig_edge, vig_from="Behind", vig_to="Uninit" *)
    property EBU; !s_ok || s !== sp; endproperty

  (* vig_rank, vig_region="Behind", vig_using="Inv" *)
    property DistRank; 2'(sp - t); endproperty
  (* vig_activation, vig_on="DistRank" *)
    property PopAct; rst_n && pop; endproperty
  (* vig_rank, vig_region="Behind", vig_using="Inv" *)
    property FairRank; 1'(!y_out); endproperty
endmodule
\end{lstlisting}

\end{document}